\documentclass[journal,onecolumn,11pt]{IEEEtran}
\usepackage{setspace,amsmath,amssymb,bm,graphicx,algorithm,algpseudocode,float,color,mathtools,tikz,physics,amsthm,multirow,booktabs,hyperref}
\usetikzlibrary{decorations.text}
\usetikzlibrary{arrows.meta, positioning, calc, patterns}
\usetikzlibrary{decorations.pathmorphing}

\usepackage[nolist]{acronym}

\usepackage{stfloats}
\usepackage{nicematrix}
\usepackage{placeins}
\NiceMatrixOptions{code-for-first-row=\scriptstyle,code-for-last-col=\scriptstyle,cell-space-limits=1.5pt}
\newcommand{\bhl}[2]{\tikz \draw[line width=\arrayrulewidth,shorten <=2pt,shorten >=2pt] (#1-|1) -- (#1-|#2);}

\newtheorem{theorem}{Theorem}
\newtheorem{corollary}{Corollary}

\newtheorem{remark}{Remark}
\newtheorem{lemma}{Lemma}

\newcommand{\ind}[1]{\mathcal{I}(#1)}
\newcommand{\chg}[1]{{#1}}
\IEEEoverridecommandlockouts
\allowdisplaybreaks

\hypersetup{hidelinks}
\begin{document}
\sloppy

\title{Age of Processed Information in Age-Threshold Edge/Cloud Offloading with Task Buffering: \\ A Fredholm Integral Equation Approach}
\author{Nail~Akar,~\IEEEmembership{Senior~Member,~IEEE,}~and~Mikl\'os~Telek
\thanks{This is an extended version of a paper submitted to the IEEE Transactions on Communications. It contains additional remarks and details that were omitted from the journal version for space.}
\thanks{N.~Akar is with the Electrical and Electronics Engineering Department, Bilkent University, Ankara, Turkey 
(e-mail:akar@ee.bilkent.edu.tr) 
} 
\thanks{M.~Telek is with the Networked Systems and Services Department, Budapest University of Technology and Economics, Budapest, Hungary 
(e-mail:telek@hit.bme.hu).}
}

\maketitle
\begin{abstract}
We study age-dependent server selection in a status update system with random arrivals and task buffering. Tasks generated by a single source arrive according to a Poisson process and are processed by one of two heterogeneous servers, namely a low-cost edge server or a faster but costlier cloud server. An arriving task either starts processing immediately or waits in a \ac{LCFS} single-task buffer, and only the most recently completed task result is of value. We use the \ac{API} as the freshness metric. At the start of each service, the task is assigned to the edge server if the instantaneous \ac{API} is below a threshold and to the cloud server otherwise. Since a buffered task learns its server only when it enters service, the decision depends on the residual service time of the task ahead of it. We show that the distribution of an auxiliary virtual age process at task arrival epochs satisfies a system of Fredholm integral equations of the second kind. We solve this system by a Nystr\"om method whose kernel evaluations reduce to absorption probabilities of multi-regime absorbing Markov chains. Given the discretized virtual age distribution, the distribution of the \ac{API}, its mean and the \ac{AVP} are obtained exactly through a second multi-regime absorbing Markov chain. The only approximation is thus the quadrature rule, whose error decays quadratically in the number of cells in all our numerical studies. The framework extends to \ac{PH} service times, and closed-form expressions are obtained for the edge-only, cloud-only and random selection benchmarks. The threshold that meets a usage cost budget is found by bisection. In all our numerical studies, the usage cost decreases and the freshness metrics increase with the threshold, so that this threshold minimizes either metric subject to the budget. A case study shows that the age-aware threshold policy is considerably fresher than an age-oblivious random selection policy with the same cost.
\end{abstract}

\acresetall

\section{Introduction}
\label{sec:intro}
The \ac{AoI} has become a standard measure of the timeliness of information in communication and networked control systems \cite{kaul_etal_infocom12,yates_survey}. Exact analysis of the \ac{AoI} and of its distribution is well developed for age-oblivious policies, in which the routing and service decisions do not depend on the current age. Graph-based arguments \cite{kaul_etal_infocom12}, the \ac{SHS} approach \cite{yates_kaul_TIT19,yates2020age} and the \ac{AMC} approach \cite{akar_gamgam_comlet23} are the main tools. A growing body of work lets the service decision depend on the age, for instance to select one of several heterogeneous servers \cite{akar_Asilomar,akar_cosandal_ulukus_arxiv25,sathyavageeswaran_yates_etal2024}. These works consider generate-at-will sources. A new update is then generated when it is needed, and the age at the decision epoch is known.

The problem changes in nature when updates arrive randomly and may wait in a buffer. The server of a buffered update is decided when the update enters service, that is, when the update ahead of it completes. The age at that future epoch depends on the age at the arrival of the buffered update and on the residual service time of the update ahead of it. This coupling is not captured by the existing methods. In this paper, we show that it leads to a system of Fredholm integral equations of the second kind. We also show that this system can be solved accurately with the absorbing Markov chain building blocks that are already used in the \ac{AoI} literature.

We develop the method for a hybrid edge/cloud computation offloading system. A stream of time-critical sensing, monitoring, or control tasks generated at a source (a sensor, a robot, a mobile device) is processed either by a resource-constrained edge server or by a cloud server. The result then becomes available to the application that consumes it. Edge processing is less costly but slower. Cloud processing is faster but costlier due to cloud billing and the communication overhead of offloading. Only the most recently completed task result is of value to the application. We therefore adopt the \ac{API} as the freshness metric, defined as the time elapsed since the generation of the most recently completed task result available to the application. The \ac{API} is the computation-offloading counterpart of the \ac{AoI}, also termed \ac{AoP} in \cite{li_etal_iotj21}, the freshness-determining event being the completion of a computation rather than the reception of a measurement. We use \ac{API} for the metric of this paper and \ac{AoI} when we refer to the status-update literature.

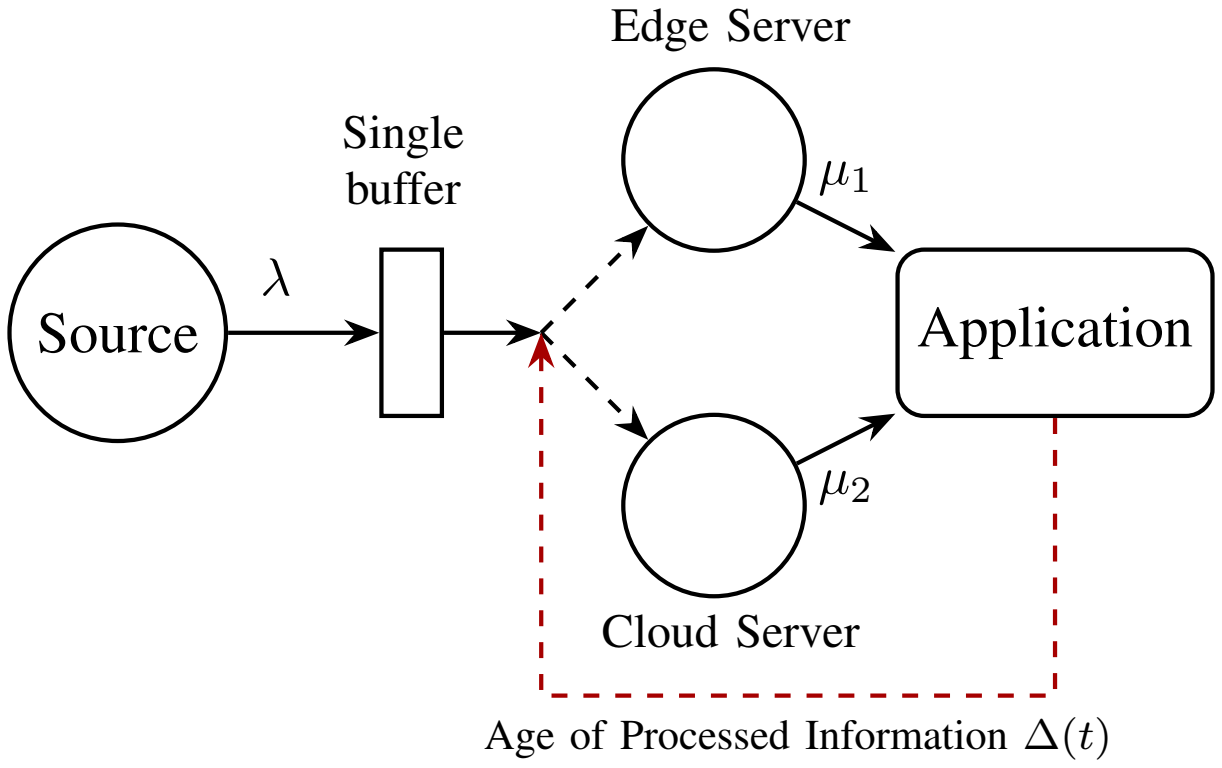
\begin{figure}
\centering
\scalebox{1}{
\begin{tikzpicture}[
>=Stealth,
thick,
source/.style = {
	draw, circle, minimum size=1.2cm 
},
buf/.style = {
	draw, rectangle, minimum width=0.4cm, minimum height=1.1cm 
},
server/.style = {
	draw, circle, minimum height=1.2cm 
},
appl/.style = {
	draw, rectangle, rounded corners=5pt,
	minimum width=1.5cm, minimum height=1.1cm 
},
arr/.style  = {->, thick},
darr/.style = {->, thick, dashed}
]

\node[source]  (src) {Source};

\node[buf, right=1.cm of src]  (buf) {};
\node[above=4pt of buf,  font=\footnotesize, align=center] {Single~~\\ buffer~~};

\node[ right=0.5cm of buf]  (switch) {};

\node[server,above right=0.8cm of switch] (srv1) {};
\node[above=-1pt of srv1,  font=\footnotesize] {~~Edge Server};

\node[server,below right=0.8cm of switch] (srv2) {};
\node[below=-1pt of srv2,  font=\footnotesize] {~~Cloud Server};

\node[appl, right=2.2cm of switch] (mon) {Application};

\draw[arr] (src) -- (buf)
node[midway, above=3pt, font=\small] {$\lambda$~~~~};

\draw[arr] (buf) -- (switch.center);

\draw[arr,dashed] (switch.center) -- (srv1);
\draw[arr,dashed] (switch.center) -- (srv2);

\draw[arr] (srv1) -- (mon)
node[midway, above=2pt, font=\small] {$\mu_1$};
\draw[arr] (srv2) -- (mon)
node[midway, below=2pt, font=\small] {$\mu_2$};
;

\coordinate (fbL) at ([yshift=-2.4cm]switch);
\coordinate (fbR) at ([yshift=-2.4cm]mon);

\draw[darr, color=red!65!black]
(mon.south) -- (fbR) -- (fbL) -- (switch.center);
\node[font=\scriptsize 
]
at ($(fbL)!0.5!(fbR)$) [yshift=-8pt] {Age of Processed Information $\Delta(t)$};
\end{tikzpicture}
}
\caption{Hybrid edge/cloud computation offloading system comprising a task source, a single buffer with overwrite policy, two servers (an edge server and a cloud server), and the consuming application. The service of the $n$th task starts at $\omega_n$ and the server used to process it is determined by the \ac{API} at the start of its service.}
\label{fig:offloadingsystem}
\end{figure}
The offloading system studied in this paper, illustrated in Fig.~\ref{fig:offloadingsystem}, is a queueing model with Poisson task arrivals, two heterogeneous servers, a single-task overwrite buffer, and a threshold rule that assigns the next task to the edge server when the instantaneous \ac{API} is below a threshold $\tau$ and to the cloud server otherwise. Poisson arrivals are the prevailing assumption in the \ac{AoI} literature on random-arrival systems \cite{kaul_etal_infocom12,costa_etal_TIT16}. We first assume exponentially distributed service times, the standard first-order model for task execution times, and extend the analysis to \ac{PH} service times in Section~\ref{sec:ph}, which in particular allows the cloud service time to be modeled as a communication delay plus a processing time, and the edge service time as a low-variability (e.g., Erlang distributed) random variable. We also assume that at most one task is in service at any time, that is, the offloading controller keeps a single task in flight. \chg{Processing two tasks simultaneously would lead to out-of-order completions, which require a different treatment. Such a treatment is possible but is outside the scope of this paper.} The single-task overwrite buffer reflects the fact that a waiting task is of no value once a newer one is available. This \ac{LCFS}-with-replacement discipline is common in the \ac{AoI} literature \cite{costa_peak,akar_gamgam_comlet23}. Buffering plays an essential analytical role and distinguishes our problem from the bufferless, generate-at-will systems that dominate the age-based server selection literature \cite{akar_Asilomar,akar_cosandal_ulukus_arxiv25}. With buffering, a task may be queued while a previous task is being processed, and the server selected for it when it eventually enters service depends on the \ac{API} at that future random time, which is coupled to the residual service time of the task in service. This coupling is what gives rise to the system of Fredholm integral equations of the second kind discussed in Section~\ref{sec:analytical}.

Standard queueing models for delay and loss cannot be exploited directly for the \ac{API}, since the size of the drop of the \ac{API} at a task completion depends on the \ac{API} value just before the drop. The tools mentioned above have mostly been applied to age-oblivious policies, and the \ac{AMC} approach models \ac{AoI} cycles rather than the \ac{AoI} process \cite{akar_gamgam_comlet23}. For the age-dependent decisions of this paper we use \acp{MRAMC}, i.e., \acp{AMC} whose generator is piecewise constant in time, whose absorption times are a sub-case of the \ac{IPH} distributions of \cite{albrecher2019inhomogeneous,albrecher2022fitting}. Our main contributions are as follows.
\begin{itemize}
    \item As our main methodological contribution, we characterize the distribution of an auxiliary virtual age process at task arrival epochs by a system of \emph{Fredholm integral equations of the second kind} \cite{rahman2007}, from which the exact distribution of the \ac{API} follows. To the best of our knowledge, this is the first use of Fredholm integral equations in the \ac{AoI}/\ac{API} literature. The methodology applies whenever a buffered, non-preemptive, age-dependent decision is made at a service start epoch whose timing is coupled to the age through a residual service time.
    \item We solve the Fredholm system by the Nystr\"om method \cite{atkinson1997,kress2014} with the composite midpoint rule. Its kernel evaluations are absorption probabilities of two-regime \acp{MRAMC}, and the discretized system is the exact transition matrix of a perturbed version of the virtual age chain. Given the discretized virtual age distribution, the \ac{API} distribution, its mean and the \ac{AVP} are obtained \emph{exactly} via a second \ac{MRAMC}. The only approximation is the quadrature rule. Its convergence is supported by classical results on the Nystr\"om method \cite{atkinson1997,kress2014}, and its second-order convergence is confirmed numerically.
    \item We extend the methodology to \ac{PH} service times by replacing scalar rates with block matrices. We obtain closed-form (matrix-exponential) expressions for the mean \ac{API}, the \ac{AVP} and the usage cost of the \ac{EO}, \ac{CO} and \ac{RS} benchmarks. We also give a bisection procedure that yields the threshold meeting a usage cost budget.
    \item We apply the method to a hybrid edge/cloud offloading system with Poisson task arrivals, two heterogeneous servers, an \ac{LCFS} single-task overwrite buffer and an \ac{API} threshold rule. To the best of our knowledge, this non-preemptive, buffered, random-arrival formulation of age-dependent dual-server selection has not been studied before. The existing literature focuses on generate-at-will arrivals \cite{sathyavageeswaran_yates_etal2024,bhati_pillai_vaze2021,akar_Asilomar,akar_cosandal_ulukus_arxiv25}, simultaneous use of both servers \cite{akar_ulukus_tcom25,bhati_pillai_vaze2021}, or queue-length-based control \cite{lin_kumar1984,walrand1984,koole1995}. A case study shows that the age-aware threshold policy is considerably fresher than the age-oblivious \ac{RS} policy with the same cost.
\end{itemize}
The present paper differs from our work on age-dependent server selection \cite{akar_Asilomar,akar_cosandal_ulukus_arxiv25}, which considers generate-at-will sources. There, the age at a decision epoch is known when the decision is made. Here, random arrivals and buffering couple the decision to a residual service time, which calls for the Fredholm formulation. \chg{In the limit where the task arrival rate $\lambda$ tends to infinity,} a fresh task is always waiting when a service ends, and the model reduces to \chg{a two-server, continuous-time counterpart of the generate-at-will setting of \cite{akar_cosandal_ulukus_arxiv25}, without the option of waiting before a new transmission.} The present analysis covers every $\lambda$.

The paper is organized as follows. Section~\ref{sec:related} reviews related work and Section~\ref{sec:pre} the preliminaries on \acp{MRAMC}. The system model is presented in Section~\ref{sec:systemmodel}. Section~\ref{sec:analytical} presents the Fredholm equation-based analysis, the Nystr\"om discretization, the computation of the performance measures, the closed-form benchmarks, and the threshold selection procedure. Section~\ref{sec:ph} describes the extension to \ac{PH} service times, Section~\ref{sec:numerical} presents the numerical results, and Section~\ref{sec:conclusions} concludes the paper.

\section{Related Work}
\label{sec:related}
Three families of dual-server studies are closely related to ours. The first addresses \ac{MEC} offloading from an \ac{AoI} perspective. The work in \cite{sathyavageeswaran_yates_etal2024} considers a generate-at-will source and a scheduler that decides, at each slot, whether to keep processing an update locally or abort and offload a fresh one, and shows the optimality of an age-threshold policy on the elapsed service time. The work in \cite{jeff_modiano2025} studies partial offloading between local and cloud processing and shows that a queue-length threshold policy is delay-optimal. Finally, \cite{jianhang_jie_ton25} studies a multi-source offloading problem from a peak \ac{AoI} perspective, and \cite{zeng_etal_iotj24} a three-tier end-edge-cloud framework. These works are generate-at-will and/or preemptive, and none of them obtains the distribution of the \ac{API} under random arrivals with buffering. \chg{Under Poisson arrivals, a preemption and pushout rule that depends on the elapsed service time of the task in service is analyzed by Laplace transforms in \cite{kesidis_dynamic_preemption}. This rule does not depend on the age.}
The second family studies AoI in heterogeneous dual-server status update systems in which both servers can be used simultaneously leading to out of order updates at the receiver. A generate-at-will dual-server system model is studied in \cite{akar_ulukus_tcom25}. Age-dependent multi-threshold server selection with discrete phase-type service times and a constraint on transmission costs is studied for a generate-at-will source with multiple servers in \cite{akar_cosandal_ulukus_arxiv25}.  In \cite{yates_isit18}, a source sends status updates to a monitor with Poisson arrivals over independent parallel routes. 
Similarly, a random arrival system using a randomized split of the arrival stream into two queues is investigated in \cite{bhati_pillai_vaze2021}. In our setting, there is a single overwrite buffer, exactly one server is used at a certain time, and the server selection is a deterministic function of the \ac{API} at service instantiation which avoids out of order update receptions.
The third family is the classical, delay-oriented literature on the control of a single queue served by two heterogeneous servers \cite{lin_kumar1984,walrand1984,koole1995} and of a single server shared by parallel queues \cite{celik_le_modiano2010,celik2012dynamic}, where the threshold is applied to queue lengths rather than to the age, and the analysis, based on Markov decision processes over a countable state space, is entirely different from ours.

\section{Preliminaries}
\label{sec:pre}
\subsection{Notation}
Uppercase bold letters are used to denote real-valued matrices whereas uppercase letters denote random variables.
Lowercase bold (plain) letters or symbols\chg{} are used to denote real-valued vectors (scalars).
The $(i,j)^{\text{th}}$ element, the $i^{\text{th}}$ row and the  $j^{\text{th}}$ column of a matrix $\bm{A}$ are denoted by $A_{i,j}$,  $A_{i,:}$,  $A_{:,j}$, respectively. Similarly, the $i^{\text{th}}$ element of a row or column vector $\bm{b}$ is denoted by $a_i$.
The notations $\bm{0}_{m \times n} $, ${\bm I_m}$, and ${\bm 1_m}$ denote a matrix of zeros of size $m \times n$, an identity matrix of size $m$, and a column vector of
ones of size $m$, respectively. When used without a subscript, size information is inferred from the context. Block matrices are partitioned by the groups of states labeling their rows and columns, and empty blocks are zero. 
\subsection{Phase-type Distribution}
A continuous \ac{PH} distributed random variable is defined as the time until 
absorption, denoted by $T$, in a finite-state \ac{CTMC} $X(t) \in \{ 1,\ldots, L,L+1 \}, \ t\geq 0$ 
with the first $L$ states being transient states, and the last state $L+1$ being the absorbing state, see \cite{neuts81,telek_book}.
Formally, $T=\min_t(X(t) = L+1 )$. 
The \ac{CTMC} $X(t)$ starts from a transient state with initial probability vector of size $
1 \times L$ denoted by $\bm{\beta}$, 
\begin{align}
\nonumber
    \bm{\beta} & = \begin{bmatrix} 
    \beta_1 ~ \beta_2 ~ \cdots ~ \beta_L \end{bmatrix}, ~
    \beta_i  = \Pr (X(0) = i), \ i=1,\ldots,L, 
\end{align}
and infinitesimal generator $\bm Q$ of the form,
\begin{align}
\bm{Q} & = \left[ \begin{array}{c|c} \bm{A} & \bm{b} \\ \hline  \bm{0} & 0 \end{array} \right], \label{absorbing}
\end{align}
for the sub-generator $\bm{A}$, and the exit-rate vector $\bm{b}=-\bm{A}\bm{1}$. In this case, we say $T \sim \text{PH}(\bm{\beta},\bm{A})$ with size $L$. We write the transient probability vector of the \ac{AMC} $X(t)$ of size $1 \times L$ at time $t$ as follows,
\begin{align}
   \bm{x}(t) & = \begin{bmatrix}
      x_1(t) ~~ x_2(t) ~~ \cdots ~~ x_L(t)   
   \end{bmatrix} , \enspace x_{i}(t)   = \Pr (X(t)=i), \nonumber
\end{align} 
which is written as,
\begin{align} \bm{x}(t) & = \bm{\beta} {\rm e}^{\bm{A}t}, \ t \geq 0. 
\label{eq:xt} \end{align} 
The absorption time $T$ of the \ac{CTMC} $X(t)$ has a cumulative distribution function (cdf) $F_T(t)= \Pr (T \leq t) $ and probability density function (pdf) $f_T(t)$, which can be written as,
\begin{align}
F_T(t) & = 1 - \bm{x}(t) \bm{1} = 1 - \bm{\beta} {\rm e}^{\bm{A}t} \bm{1}, \\
f_T(t) & = \dv{F_T(t)}{t} = - \bm{\beta} {\rm e}^{\bm{A}t} \bm{A} \bm{1}, \  
\label{phase_type}
\end{align}
for $t \geq 0$. Moreover, the $\ell^{\text{th}}$ moment of $T$ can be written in closed form through the following expression \cite{telek_book},
\begin{align*}
    \mathbb{E}[T^\ell] & = \ell! \bm{\beta} (-\bm{A})^{-\ell} \bm{1}.  
\end{align*}
\ac{PH} distributions are very general and they include the exponential, hyper-exponential, Erlang, and Coxian distributions  
as its sub-cases \cite{neuts81}.

CTMCs with $J>1$ absorbing states $\{L+1,L+2,\ldots,L+J\}$ 
define a multi-terminal \ac{PH} distribution in which case
the infinitesimal generator of this \ac{CTMC} has the form
\begin{align}
\bm{Q} & = \left[ \begin{array}{c|c} \bm{A} & \bm{B} \\ \hline \bm{0} & \bm{0} \end{array} \right], 
\label{eq:multiterminal}
\end{align}
where the transitions among the transient states are governed by the sub-generator $\bm{A}$, and the transitions from the transient states to the absorbing states are described by $\bm{B}$, the so-called exit-rate matrix, where $-\bm{A}\bm{1} = \bm{B} \bm{1}$ and the $j$th column of $\bm{B}$, $\bm{B}_{:,j}$, contains the transition rates to absorbing state $L+j$.

Assuming that the \ac{CTMC} $X(t)$ starts from a transient state and its initial probability vector is $\bm{\beta}$, 
the distribution of the time to absorption is the same as in
\eqref{phase_type} and 
the joint density of the time to absorption and the absorbing state is given by
\begin{align}
 \lim_{\delta\to 0}\frac{1}{\delta}\Pr(t < T \leq t+\delta, X(T)=L+j) = \bm{\beta} e^{\bm{A}t} \bm{B}_{:,j} . \label{eq:MTPH}
\end{align}
The conditional absorbing time density is given by
\begin{align}
\lim_{\delta\to 0}\frac{1}{\delta}\Pr(t < T \leq t+\delta \ | \ X(T)=L+j)  
& = \lim_{\delta\to 0}\frac{1}{\delta}\frac{\Pr(t < T \leq t+\delta, X(T)=L+j)}{\Pr(X(T)=L+j)} 
\nonumber \\ &  
= \frac{\bm{\beta} e^{\bm{A}t} \bm{B}_{:,j}}{\bm{\beta} (-\bm{A})^{-1} \bm{B}_{:,j}}. \label{eq:MTPHcond}
\end{align}

\subsection{Inhomogeneous Phase-Type Distribution}
\ac{IPH} distributions were introduced in
\cite{albrecher2019inhomogeneous} as a flexible generalization of the \ac{PH}
distribution whose generator is given in \eqref{absorbing}. While standard \ac{PH} distributions are defined
as the absorption time of a \ac{CTMC} with
constant transition rates, \ac{IPH} distributions allow the underlying rates to vary
deterministically over time. In fact, the generator of the absorbing \ac{CTMC} that underlies an \ac{IPH} distribution has the form,
\begin{align}
\bm{Q}(t) & = \left[ \begin{array}{c|c} \bm{A}(t) & \bm{b}(t) \\ \hline  \bm{0} & 0 \end{array} \right], \label{IPH}
\end{align}
where the underlying \ac{CTMC} $X(t)$ is an \ac{IAMC} and 
exit-rate vector $\bm{b}(t)=-\bm{A}(t)\bm{1}$. 
In the next subsection, we restrict this general time dependence to be piecewise constant and we subsequently introduce \ac{MRAMC} and \ac{MRPH} distributions. 

\subsection{Multi-regime Phase-type Distribution}
\label{subsection:MRAMC}
\ac{MRAMC} is an \ac{IAMC} whose transition rates are piecewise constant functions of time and we refer to the time to absorption in an \ac{MRAMC} as a \ac{MRPH} distribution. 
Specifically, the elapsed time is divided into a finite number of intervals $[\tau_{i-1},\tau_{i})$, called regime-$i$, where $\tau_i,i=1,\ldots,I-1, \ \tau_i < \tau_{i+1},$ are the finite thresholds with $\tau_0 = 0, \ \tau_{I}=\infty$. In regime-$i$, the generator matrix of the \ac{CTMC} $X(t)$ is denoted by $\bm{Q}_i$ which is written as,
\begin{align}
\bm{Q}_i & = \left[ \begin{array}{c|c} \bm{A}_i & \bm{B}_i \\ \hline \bm{0} & \bm{0} \end{array} \right], \label{absorbing_regimei}
\end{align}
where $\bm{B}_i\bm{1} = - \bm{A}_i \bm{1}$.
During regime-$i$, the transitions among the transient states are governed by the sub-generator $\bm{A}_i$, and the transitions from the transient states to the absorbing states are described by $\bm{B}_i$, the so-called exit-rate matrix in regime-$i$. 
Subsequently, we define the transient probability vector $\bm{x}(t)$ as in \eqref{eq:xt} which is written as,
\begin{align}
\bm{x}(t) & = \bm{\beta}_i {\rm e}^{\bm{A}_i (t-\tau_{i-1})}, \ \tau_{i-1} \leq t < \tau_{i}, \label{xt2}
\end{align}
where
\begin{align}
    \bm{\beta}_1 & = \bm{\beta}, \ \bm{\beta}_{i+1} = \bm{\beta}_{i} {\rm e}^{\bm{A}_{i} (\tau_i - \tau_{i-1})}. \label{betaevolution}
\end{align}
Using the expression \eqref{xt2}, the cdf of the absorption time $T$ of the \ac{MRAMC} can be written as, 
\begin{align}
    F_T(t) & = 1 - \bm{\beta}_i {\rm e}^{\bm{A}_i (t-\tau_{i-1})} \bm{1},\ \tau_{i-1} \leq t < \tau_{i},
\end{align}
which is said to possess the so-called \ac{MRPH} distribution. 

We are also interested in the absorption probability row vector in regime-$i$
denoted by $\bm{\gamma_{i}}$ whose $j$th element is the absorption probability in regime-$i$ to absorbing state-$j$, i.e., 
$\Pr(X(\tau_{i-1})\in\{1,\ldots,L\}, X(\tau_{i})=L+j ),$    
which can be expressed as
\begin{align}
 \bm{\gamma_{i}} & = \bm{\beta}_i  ( {\rm e}^{\bm{A}_i (\tau_i - \tau_{i-1})} - \bm{I}) \bm{A}_i^{-1} \bm{B_i}, \ 1 \leq i <  I, \\ 
  \bm{\gamma_{I}} &  = -\bm{\beta}_I \bm{A}_I ^{-1} \bm{B_{I}}. \label{absorptionfinal}
\end{align}
Summing over all regimes, we obtain the absorption probability vector 
$
 \bm{\gamma} = \sum_{i=1}^I \bm{\gamma_i},
$
whose $j$th element, $\bm{\gamma}_j$, amounts to the probability that the \ac{MRAMC} is absorbed into absorbing state-$j$.
For $\tau_{i-1} \leq t < \tau_{i}$, the conditional absorption time density of the \ac{MRAMC} is given by
\begin{align}
  \lim_{\delta\to 0}\frac{1}{\delta}\Pr(t < T \leq t+\delta|X(T)=L+j) 
& = \lim_{\delta\to 0}\frac{1}{\delta}\frac{\Pr(t < T \leq t+\delta, X(T)=L+j)}{\Pr(X(T)=L+j)} \nonumber\\
& = \frac{\bm{\beta}_i {\rm e}^{\bm{A}_i (t-\tau_{i-1})} (\bm{B}_i)_{:,j}}{\bm{\gamma}_j}. \label{eq:MRMTPHcond}
\end{align}
The \ac{MRAMC} $X(t)$ 
is characterized with the  
4-tuple
\(
\left( \bm{\beta},\{ \tau_i \}_{i=1}^{I-1},\{ \bm{A}_i \}_{i=1}^{I}, \{ \bm{B}_i \}_{i=1}^{I}\right). \)
Note that the original PH distribution is a sub-case of \ac{MRPH} with number of regimes $I=1$, and number of absorbing states $J=1$. Although \ac{MRAMC} arises naturally in some queueing systems, it can also be used to approximate the behavior of an \ac{IAMC}.

\section{System Model}\label{sec:systemmodel}

We consider the single-source 
computation offloading system where tasks
arrive according to a Poisson process with rate $\lambda > 0$, see Fig.~\ref{fig:offloadingsystem}. 
There are two servers (independent of each other) available for processing, e.g., a local/edge server and a remote cloud server. Server~1 (the edge server) has service time $S_1$, and server~2 (the cloud server) has service time $S_2$. The service times of successive tasks at each server are independent and identically distributed (iid), and they are independent of the arrival process. The analysis is first carried out for exponential service times with rate $\mu_1$ and $\mu_2$, respectively, and is then extended in Section~\ref{sec:ph} for \ac{PH} service times with representations $(\bm{\alpha}_1,\bm{S}_1)$ and $(\bm{\alpha}_2,\bm{S}_2)$, respectively, in which case $\mu_i$ denotes the reciprocal of the mean service time of server~$i$. \chg{Server~1 is used when the \ac{API} is below the threshold $\tau \in [0,\infty]$, and server~2 is used otherwise. Hence $\tau=\infty$ and $\tau=0$ give the edge-only and cloud-only policies of Section~\ref{sec:benchmarks}.} 
When the service of a 
task is ongoing, a new 
task is queued in a buffer employing an overwrite policy for which a new task replaces the 
task currently waiting in the buffer.
Therefore, the buffer holds at most one task.
Moreover, tasks in service are not preempted.
We need the following definitions for the server selection policy.

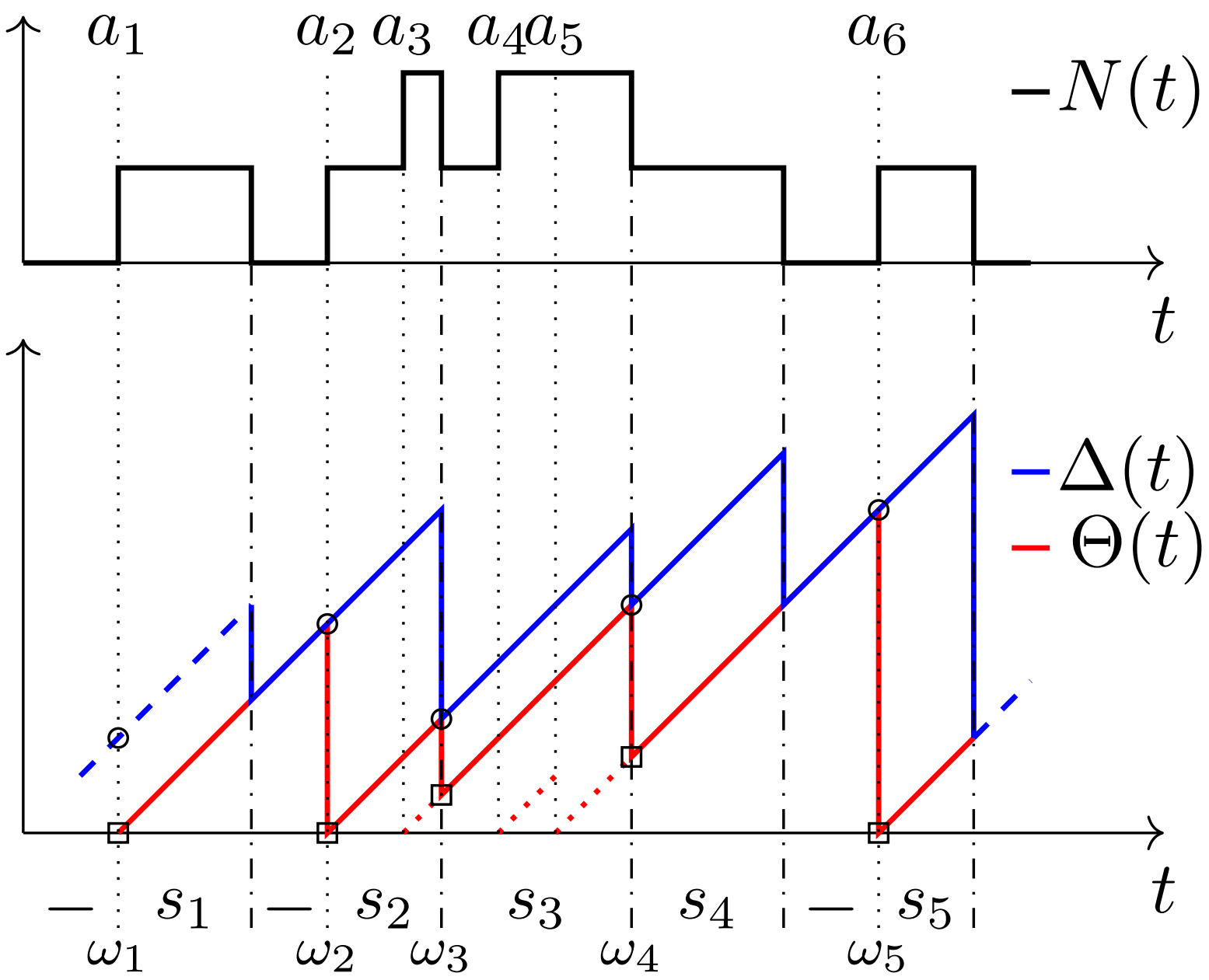
\begin{figure}
    \centering
\resizebox{0.6\textwidth}{!}{
\begin{tikzpicture}
\draw[->] (0,3) -- (6.,3);
\draw (6.,2.7)  node{$t$};
\draw[->] (0,3) -- (0,4.3);
\draw (5.3,3.9)  node[right]{$N(t)$};	
\draw[thick] (5.2,3.9)  -- (5.4,3.9); 

\draw[thick] (0,3)  -- (0.5,3) -- (0.5,3.5) -- (1.2,3.5) -- (1.2,3) -- (1.6,3) -- (1.6,3.5) -- (2,3.5) -- (2,4) -- (2.2,4) -- (2.2,3.5) -- (2.5,3.5) -- (2.5,4) -- (3.2,4) -- (3.2,3.5) -- (4,3.5) -- (4,3) -- (4.5,3) -- (4.5,3.5) -- (5,3.5) -- (5,3) -- (5.3,3); 

\draw[->] (0,0) -- (6.,0);
\draw (6.,-0.3)  node{$t$};
\draw[->] (0,0) -- (0,2.6);
\draw (5.3,1.9)  node[right]{$\Delta(t)$};	
\draw[thick,blue] (5.2,1.9)  -- (5.4,1.9); 
\draw (5.3,1.5)  node[right]{$\,\Theta(t)$};	
\draw[thick,red] (5.2,1.5)  -- (5.4,1.5); 

\draw[thick,red] 
(0.5,0)  -- (1.6,1.1) -- (1.6,0) -- (2.2,0.6) -- (2.2,0.2) -- (3.2,1.2) --  (3.2,0.4) -- (4.5,1.7) -- (4.5,0) -- (5,0.5);
\draw[thick,red,dotted] (2,0) -- (2.2,0.2);
\draw[thick,red,dotted] (2.5,0) -- (2.8,0.3);\draw[thick,red,dotted] (2.8,0) -- (3.2,0.4);

\draw[thick,blue,dashed] (0.3,0.3) -- (1.2,1.2) ;
\draw[thick,blue] (1.2,1.2) -- (1.2,0.7) -- (2.2,1.7) -- (2.2,0.6) -- (3.2,1.6) -- (3.2,1.2) -- (4,2) -- (4,1.2) -- (5,2.2) -- (5,0.5);
\draw[thick,blue,dashed] (5,0.5) -- (5.3,0.8) ;

\foreach \i/\p in {1/0.85,2/1.9,3/2.7,4/3.6,5/4.75}
\draw (\p,-0.4)  node{\small $s_{\i}$};

\foreach \i/\p in {1/0.5,2/1.6,3/2,4/2.5,5/2.8,6/4.5}
\draw (\p,4.2)  node{\small $a_{\i}$};

\foreach \p in {0.25,1.4,4.25}
\draw (\p,-0.4)  node{$-$};

\foreach \i in {0.5,1.6,4.5}
\draw[dotted] (\i,-0.5) -- (\i,4) ;

\foreach \i in {1.2,2.2,3.2,4,5}
\draw[dash dot] (\i,-0.5) -- (\i,3.5) ;

\foreach \i in {2,2.5,2.8}
\draw[dotted] (\i,-0.0) -- (\i,4.0) ;

\foreach \x/\y in {0.5/0.5,1.6/1.1,2.2/0.6,3.2/1.2,4.5/1.7}
\draw (\x,\y) circle [radius=0.05];

\def\zz{0.05}
\foreach \x/\y in {0.5/0.,1.6/0,2.2/0.2,3.2/0.4,4.5/0}
\draw (\x-\zz,\y-\zz) rectangle (\x+\zz,\y+\zz);

\foreach \i/\p in {1/0.5,2/1.6,3/2.2,4/3.2,5/4.5}
\draw (\p,-0.65)  node{\scriptsize $\omega_{\i}$};

\end{tikzpicture}	
}
\caption{Evolution of the number of tasks in the system, $N(t)$, the \ac{API} process, $\Delta(t)$, and virtual age process, $\Theta(t)$. Circles indicate the points where the system makes 
age-dependent decisions about which server processes the starting task. The arrival \chg{instant} of task $i$ is denoted by $a_i$ and the beginning of service and the service time of the $i$th served task are denoted by $\omega_i$ and $s_i$, respectively. The $4$th task is dropped by the $5$th one in the figure.}
\label{fig:deltatheta}
\end{figure}

Let the \emph{occupancy process} $N(t) \in \{0,1,2\}$ denote the number of tasks in the system that have been generated but whose result has not yet been delivered. The \ac{API} process is $\Delta(t) = t - G(t)$, where $G(t)$ is the generation time of the most recently delivered task result. It grows at unit rate except when a new task result is delivered. As exemplified in Fig.~\ref{fig:deltatheta}, $\Delta(t)$ has a complex dependence on the past history of the system, which makes its direct analysis complicated. We therefore introduce the auxiliary \emph{virtual age process} $\Theta(t) = t - H(t)$, where $H(t)$ is the generation time of the task currently being served if the server is busy, or of the last served task if the system is idle. It grows at unit rate except when a new task starts service.
The main advantage of the virtual age process is that between consecutive arrival \chg{instants} its behavior depends only on a single continuous variable, the virtual age right before the arrival. Recall that a task is allowed to receive service using one of the two servers based on a threshold policy on 
the \ac{API} process $\Delta(t)$.
\chg{At the instant $t$ at which a task enters service, the system decides which server to use, and $\Delta(t)=\Theta(t^-)$, see Fig.~\ref{fig:deltatheta}.}
The server is chosen once based on the virtual age of the system just before service entry, $\Theta(t^-)$, or the \ac{API} process right after the service entry, $\Delta(t)$. If $\Theta(t^-) < \tau$, or equivalently $\Delta(t) < \tau$, the task is served by server~1 at rate $\mu_1$ for its entire service.
If $\Theta(t^-) \geq \tau$ or equivalently $\Delta(t) \geq \tau$, then the task is served by server~2 (the cloud server) at rate $\mu_2$. There is no mid-service switching, i.e., when service starts at a given server, that server is held responsible for the task until its service is over. The event $\Theta(t^-)=\tau$ has probability zero, so whether the tie is assigned to server~1 or server~2 does not affect any result. 
Our primary goal is the analysis of density and mean, respectively, of the steady-state \ac{API}, denoted by $\Delta$, 
\begin{align}
  f_{\Delta}(x) \dd{x} &= \lim_{t \rightarrow \infty} \Pr(\Delta(t) \in \dd{x}), \\ 
  \bar{\Delta} & = \int_{x=0}^\infty x f_{\Delta}(x) \dd{x}. 
\end{align}
Let us also define the mode process $Y(t) \in \{0,1,2\}$ which is equal to $i$ when server~$i$ is busy at time $t$, $i=1,2$, and to $0$ when the system is idle. We define the utilization of server~$i$ as the long-run fraction of time it is busy,
\begin{align}
  u_i &= \lim_{T \rightarrow \infty} \frac{1}{T}\int_0^T \ind{Y(t)=i} \dd{t}, \quad i=1,2,
\end{align}
where $\ind{\mathcal{A}}$ is the indicator of condition $\mathcal{A}$. 
We denote the time-averaged usage cost by $\bar{J}$, defined as
\begin{align}
   \bar{J} & = c_1 u_1 + c_2 u_2, \label{eq:cost}   
\end{align}
where $c_i,i=1,2$ is the cost per unit of busy time of server~$i$. Since the mean cost of processing one task at server~$i$ is $c_i/\mu_i$, a natural cost/freshness trade-off arises when
\begin{align}
  {c_2}/{\mu_2} > {c_1}/{\mu_1}, \label{eq:tradeoff}
\end{align}
i.e., when the faster server is also the costlier one per processed task, which we assume throughout. We note that by the PASTA property, $u_i$ coincides with the probability that an arriving task finds server~$i$ busy, which will be a by-product of the analysis of Section~\ref{sec:analytical}.
In addition to the mean \ac{API}, we are interested in the \ac{AVP} for a given age threshold $\eta > 0$,
\begin{align}
  V(\eta) & = \lim_{t \rightarrow \infty} \Pr(\Delta(t) > \eta) = \int_{x=\eta}^\infty f_{\Delta}(x) \dd{x},
\end{align}
which is a meaningful metric when the application tolerates stale information up to a deadline $\eta$ only.

The problem of interest is,
\begin{align}
\min_{\tau \in [0,\infty]} \ \Psi(\tau) \quad \text{subject to} \quad \bar{J}(\tau) \leq b, \label{optimization}
\end{align}
where $b$ denotes the budget on usage cost, and the objective $\Psi(\tau)$ is either the mean \ac{API} $\bar{\Delta}(\tau)$ or the \ac{AVP} $V_\tau(\eta)$ for a given $\eta$, the subscript making the dependence on the threshold explicit. The two age-oblivious benchmark policies are the \ac{EO} policy, in which every task is processed by the edge server, i.e., $\tau = \infty$, and the \ac{CO} policy, where processing is done only by the cloud server, i.e., $\tau=0$. Closed-form expressions for their performance are given in Section~\ref{sec:bench}.
The solution of \eqref{optimization} is discussed in Section~\ref{sec:alg2}, after the performance measures of the benchmarks have been obtained in closed form.
The next section describes the analytical model we propose to solve for $\bar{\Delta}$ and $\bar{J}$ 
for a given threshold $\tau$.
\section{Analytical Model}
\label{sec:analytical}
\chg{Section~\ref{sec:virtual} computes the distribution of the virtual age $\Theta(t)$ right before task arrivals. Section~\ref{sec:apidist} uses it to obtain the distribution of the \ac{API} with the \ac{AMC} approach, and Section~\ref{sec:num2} evaluates this distribution exactly for the discretized virtual age distribution. Section~\ref{sec:benchmarks} gives the benchmark policies in closed form, and Section~\ref{sec:alg2} selects the threshold for a given budget.}
\subsection{Virtual Age Process}\label{sec:virtual}
\begin{figure}
\centering
\resizebox{0.6\linewidth}{!}{
\begin{tikzpicture}[node distance =4 cm]
\node[circle, draw] (p1) {$\mathrm{p1}$};
\foreach \from/\name in {p1/p2}
\node[circle, draw] (\name) [below of= \from] {$\mathrm{\name}$};
\foreach \from/\name in {p1/t1,p2/t2}
\node[circle, draw] (\name) [right of= \from] {$\mathrm{\name}$};

\node[circle, draw] (id) [below right  of= t1, xshift=-0.6cm, yshift=0.6cm] {$idle$};

\coordinate (shift1) at (1.2,0.9);
\foreach \from in {p1,t1,id}
\draw[-{Latex[length=3mm]}] (\from)  to node [above] {$\lambda$} ++(shift1);

\coordinate (shift2) at (1.2,-0.9);
\foreach \from in {p2,t2}
\draw[-{Latex[length=3mm]}] (\from)  to node [below] {$\lambda$} ++(shift2);

\def\ox{-2.1cm}\def\oy{1.0cm}
\node [right of =p1,xshift=\ox,yshift=\oy] {$\phi_1(x\!+\!y)$};
\node [right of =p2,xshift=\ox,yshift=-\oy] {$\phi_2(x\!+\!y)$};
\node [right of =t1,xshift=\ox,yshift=\oy] {$\phi_1(y\!+\!u)$};
\node [right of =t2,xshift=\ox,yshift=-\oy] {$\phi_2(y\!+\!u)$};
\node [right of =id,xshift={\ox+0.3cm},yshift=\oy] {$\phi_0(y\!+\!u\!+\!v)$};

\def\yy{3.4cm}
\node [below of =p1,yshift=\yy] {$\phi_1(x)$};
\node [below of =p2,yshift=\yy] {$\phi_2(x)$};
\node [below of =t1,yshift={\yy-0.2cm}] {$\begin{array}{c}\phi_0(x) \\ x< \tau\end{array}$};
\node [below of =t2,yshift={\yy-0.2cm}] {$\begin{array}{c}\phi_0(x) \\ x\ge \tau\end{array}$};

\draw[-{Latex[length=3mm]}] (p1)  to node [above] {$\mu_1 \mathcal{I}(x\!+\!y\!<\!\tau)$} (t1);
\draw[-{Latex[length=3mm]}] (p1)  to node [pos=0.25,sloped,above] {$\mu_1 \mathcal{I}(x\!+\!y\!\ge\!\tau)$} (t2);
\draw[-{Latex[length=3mm]}] (t1)  to node [above] {$\mu_1$} (id);
\draw[-{Latex[length=3mm]}] (p2)  to node [pos=0.25,sloped,below] {$\mu_2 \mathcal{I}(x\!+\!y\!<\!\tau)$} (t1);
\draw[-{Latex[length=3mm]}] (p2)  to node [below] {$\mu_2 \mathcal{I}(x\!+\!y\!\ge\!\tau)$} (t2);
\draw[-{Latex[length=3mm]}] (t2)  to node [below] {$\mu_2$} (id);

\draw[pattern=north east lines, pattern color=red, draw=red, 
opacity=0.3] ($(p1)+(0,-2.0)$) ellipse (1.0 and 2.8) ;
\node[below of= p1, yshift=2.0cm]  { $y$};
\draw[color=red,fill=red!20,fill opacity=0.3] ($(t1)+(0,-2.0)$) ellipse (1.0 and 2.8) ;
\node[below of= t1, yshift=2.0cm]  { $u$};
\draw[color=blue,fill=blue!20,fill opacity=0.3] (id) ellipse (0.8 and 1.2);
\node[above of= id, yshift=-3.2cm]  {$v$};
\end{tikzpicture}
}
\caption{State transition diagram of the \ac{MRAMC} $Y(t)$ together with the initial state at an arrival and the final state at the next arrival. $y$, $u$ and $v$ denote the times spent in the $p$, $t$ and $idle$ blocks of the state space. When $x > \tau$ the indicator functions are constant (independent of $y$) and the \ac{MRAMC} reduces to an \ac{AMC}.}
\label{fig:transitions}
\end{figure}
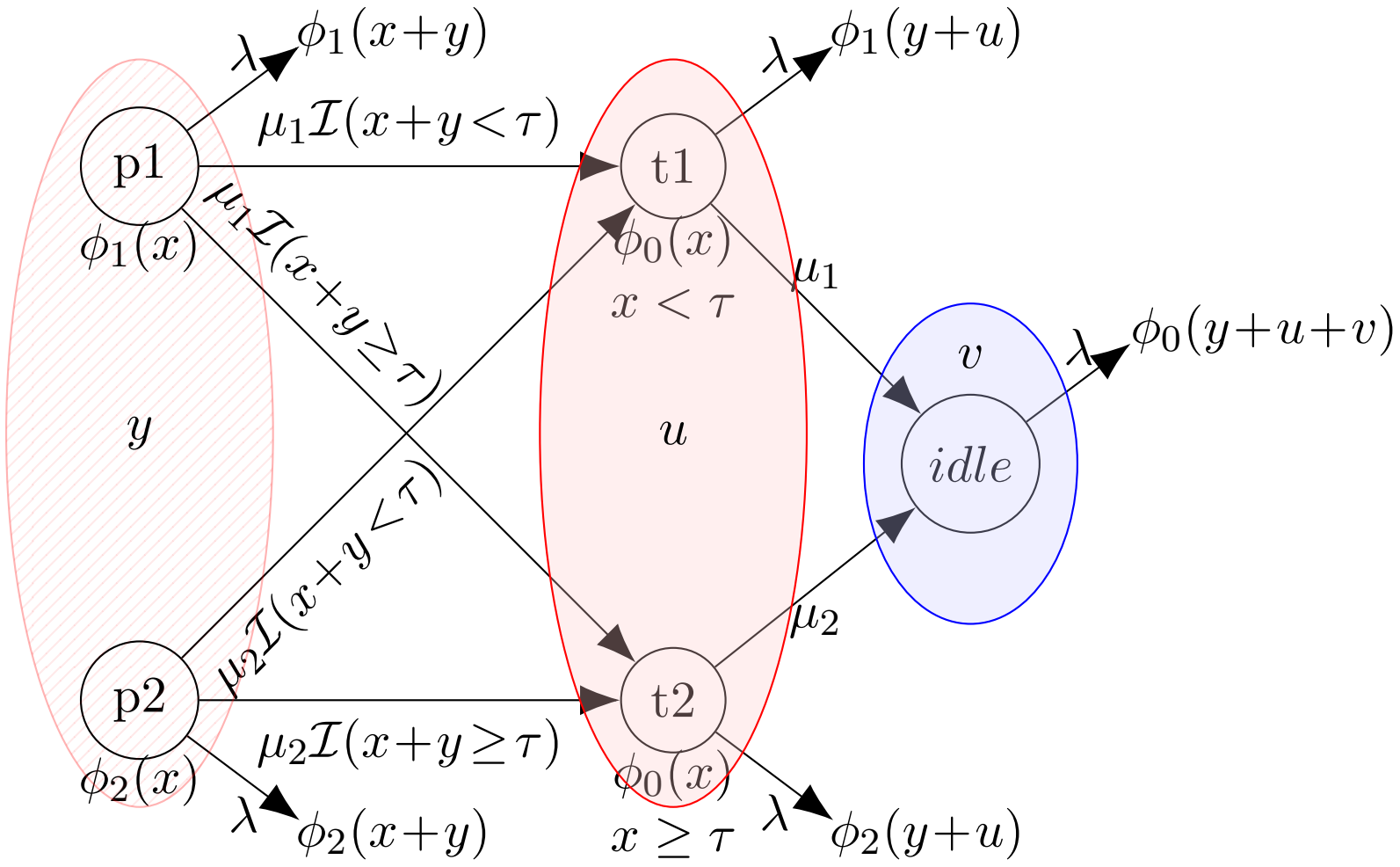

Recall the mode process $Y(t)\in\{0,1,2\}$ of Section~\ref{sec:systemmodel} and consider the joint process $(Y(t),\Theta(t))$.
Let $a_n$ denote the arrival time of the $n$th task. 
We are interested in finding the following joint density for $i \in \{0,1,2\}, x \in[0,\infty)$,  
\begin{align}
   \phi_i(x) \dd{x} & = \lim_{n\to\infty} \Pr \big(Y(a_n^-)=i, \, \Theta(a_n^-) \in \dd{x} \big),
   \label{jointdensity}
\end{align}
where $\Theta \in \dd{x}$ stands for $x < \Theta \leq x+\dd{x}$. This is \chg{the distribution of the joint process $(Y(t),\Theta(t))$ right before a task arrival.} To evaluate this quantity, we investigate the evolution of the process $(Y(t),\Theta(t))$ between two consecutive arrivals and compute the invariant distribution of this evolution. \chg{We sample at arrival epochs for two reasons. The absorbing chain of Theorem~\ref{th:aoi} starts at the generation of a tagged task, which is an arrival epoch. By the PASTA property, the arrival-epoch distribution also gives the server utilizations.} 
The key observation is that, by the memoryless property of the exponential distribution, the evolution of $(Y(t),\Theta(t))$ on the interval $[a_n,a_{n+1})$ depends on the past only through $(Y(a_n^-),\Theta(a_n^-))$. Consequently, the sequence
$Z_n = (Y(a_n^-),\Theta(a_n^-))$, $n \geq 1$, is a discrete-time Markov process on the general state space $\mathcal{E} = \{0,1,2\} \times [0,\infty)$, with transition kernel
\begin{align}
   K_{ij}(x,z)\dd{z} & = \Pr \big(Y(a_{n+1}^-)=j, \Theta(a_{n+1}^-) \in \dd{z} \,|\, Y(a_n^-)=i, \Theta(a_n^-)=x \big),
   \label{eq:kerneldef}
\end{align}
for $i,j \in \{0,1,2\}$, $x,z \in [0,\infty)$. The following theorem identifies the object to be computed.
\begin{theorem}[Kernel form]
\label{th:kernel}
The densities $\phi_i(x)$, $i \in \{0,1,2\}$, form the unique invariant probability distribution of the Markov chain $Z_n$, i.e., they solve the homogeneous system of Fredholm integral equations of the second kind
\begin{align}
  \phi_j(z) & = \sum_{i=0}^2 \int_{x=0}^\infty \phi_i(x) K_{ij}(x,z) \dd{x}, \quad j \in \{0,1,2\}, \label{eq:kernel}
\end{align}
together with the normalization $\sum_{j=0}^2 \int_{x=0}^\infty \phi_j(x) \dd{x} = 1$.
\end{theorem}
\begin{proof}
The Markov property of $Z_n$ is argued above and \eqref{eq:kernel} is the invariance equation $\phi = \phi K$ written in terms of densities. Let $\mathcal{A}=\{0\}\times(\tau,\infty)$. A task that arrives in $\mathcal{A}$ starts service at server~2 at once, so the law of $Z_{n+1}$ is the same for every starting point in $\mathcal{A}$, and $\mathcal{A}$ is an atom of $Z_n$. From any state, $Z_{n+1}\in\mathcal{A}$ holds if the next inter-arrival time exceeds $\tau$ and the service in progress, if any, and the service of the arriving task both end before the next arrival. By the memoryless property of the service and inter-arrival times, this probability depends on the state only through the mode, and it is bounded below by some $p>0$. The atom is therefore reached in one step with probability at least $p$ from every state. Hence, $Z_n$ is uniformly ergodic and has a unique invariant probability distribution \cite{meyn_tweedie}. This distribution has a density in the virtual age, because the virtual age at an arrival epoch is the sum of an elapsed time and part of an exponential inter-arrival time.
\end{proof}
Equation \eqref{eq:kernel} is the age-dependent counterpart of Lindley-type integral equations for embedded chains, with the server selection rule entering through the kernel. The remainder of this subsection makes the kernel $K$ explicit, with the help of the \ac{MRAMC} in Fig.~\ref{fig:transitions}, and reduces \eqref{eq:kernel} to a system on the bounded interval $[0,\tau)$. The equation is of Fredholm and not of Volterra type because, once the service in progress ends, the age of the buffered task does not depend on the virtual age $x$ of the task in service, except through the indicator $\ind{x+y<\tau}$ that selects its server. The density at $z$ therefore collects contributions from every $x$ in $[0,\tau)$.

We characterize the evolution of the process $(Y(t),\Theta(t))$ between two consecutive task arrivals with the help of the \ac{MRAMC} in Fig.~\ref{fig:transitions}. 
Suppose that a tagged task arrives when the process is in state $(1,x)$, i.e., the server is serving a previous task in mode-1 with virtual age $x$, so that the tagged task enters the buffer and the \ac{MRAMC} of Fig.~\ref{fig:transitions} starts from state $\mathrm{p}1$. Either a new task arrives after $y$ time units and replaces the tagged task, the virtual age being $x+y$ at that arrival, or the ongoing service completes after $y$ time units and the tagged task starts service in state $\mathrm{t}1$ (resp. $\mathrm{t}2$) at rate $\mu_1$ (resp. $\mu_2$) if $x+y \leq \tau$ (resp. $x+y > \tau$), with virtual age $y$, the time the tagged task has spent in the system. From $\mathrm{t}1$, either a new task arrives after $u$ time units, finding the state $(1,y+u)$, or the tagged service completes after $u$ time units, upon which the chain enters $idle$ and the next task arrives after $v$ further time units, finding the state $(0,y+u+v)$. 
If the system state is $(0,x)$ at the arrival of the tagged task
and $x\le \tau$ (resp. $x > \tau$), the \ac{MRAMC} in Fig. \ref{fig:transitions} starts from state $\mathrm{t}1$ (resp. $\mathrm{t}2$). In this case, we have $y=0$.

In order to simplify the analytical description and utilize the similarities of states $\mathrm{p}1,\mathrm{t}1$ and $\mathrm{p}2,\mathrm{t}2$, we introduce a vector based description using the following notation.
\begin{align*}
\kappa_1&= \int_{0}^{\tau}\!\phi_0(x)\dd{x}, 
~~\kappa_2= \int_{\tau}^\infty \!\phi_0(x)\dd{x},
~~ \bm{\kappa}=[\kappa_1 ~~ \kappa_2 ],
\\
~~\varphi_1&= \int_{\tau}^{\infty}\!\!\phi_1(x)\dd{x},
~~\varphi_2= \int_{\tau}^{\infty}\!\!\phi_2(x)\dd{x},
~~\bm{\varphi}=[\varphi_1 ~~ \varphi_2],
\\ 
\bm{\phi}(x)&=[\phi_1(x) ~ \phi_2(x)],
~
\bm{G}=\begin{bmatrix}
\!-\mu_1\!-\!\lambda & \\
& \!\!\!\!-\mu_2\!-\!\lambda 
\end{bmatrix},
~\bm{g}=\begin{bmatrix}
\mu_1 \\
\mu_2
\end{bmatrix}\!.
\end{align*}

\begin{corollary}
\label{th:virtual}    
The virtual age distribution right before an arrival \chg{instant} satisfies the following equations, which are \eqref{eq:kernel} with the kernel $K$ written out in terms of the \ac{MRAMC} of Fig.~\ref{fig:transitions}.
\begin{align}
&\phi_0(z)=
\bm{\kappa} \int_{u=0}^z \!\!e^{\bm{G}u} \bm{g} e^{-\lambda (z-u)} \lambda \dd{u} 
\nonumber\\&
+\int_{x=0}^{\infty} \!\bm{\phi}(x) 
\int_{y=0}^z \!\!e^{\bm{G}y} \bm{g}  \left(\ind{x+y\!<\!\tau} \bm{e_1}+\ind{x+y\!>\!\tau} \bm{e_2}\right) 
\nonumber\\&
~~~~\cdot \int_{u=0}^{z-y} \!\!e^{\bm{G}u} \bm{g} e^{-\lambda (z-y-u)} \lambda \dd{u}
\dd{y}  \dd{x} ,
\label{eq:phi0}
\\
&\bm{\phi}(z)=
\bm{\kappa}  e^{\bm{G}z} \lambda
+\int_{x=0}^z \!\bm{\phi}(x)  e^{\bm{G}(z-x)} \lambda \dd{x}
\nonumber\\&
+\int_{x=0}^{\infty} \!\!\bm{\phi}(x) \int_{y=0}^z \!e^{\bm{G}y} \bm{g}  \left(\ind{x+y\!<\!\tau} \bm{e_1}+\ind{x+y\!>\!\tau} \bm{e_2}\right) 
\nonumber\\&
~~~~\cdot e^{\bm{G}(z-y)}\lambda
\dd{y}  \dd{x},
\label{eq:phizvec}
\\
&1=\sum_{\ell=0}^2 \int_{x=0}^\infty \phi_\ell(x) \dd{x} ~,
\label{eq:norm}
\end{align}
where $\bm{e_1}=[1 ~~ 0]$, $\bm{e_2}=[0 ~~ 1]$. 
\end{corollary}

\begin{proof}
The terms are the entries of the kernel $K$ in \eqref{eq:kerneldef}, read off the transition diagram of Fig.~\ref{fig:transitions}, e.g., the first term of \eqref{eq:phi0} describes the case in which the \ac{MRAMC} starts from $\mathrm{t}1$ (probability $\kappa_1$) or $\mathrm{t}2$ (probability $\kappa_2$), the service of the tagged task completes after $u$ time units, upon which the state $idle$ is entered, and the next task arrives after $v = z-u$ further time units. The second term describes the case in which the chain starts from $\mathrm{p}1$ or $\mathrm{p}2$ with virtual age $x$, the ongoing service completes after $y$ time units, the tagged task is served at rate $\mu_1$ if $x + y \leq \tau$ and $\mu_2$ otherwise, and completes before the next arrival. The terms of \eqref{eq:phizvec} follow similarly, and \eqref{eq:norm} is the normalization.
\end{proof}

The observation that for $x>\tau$ the considered system exhibits simple time homogeneous \ac{AMC} behavior (the indicator functions in Fig.~\ref{fig:transitions} are then constant) suggests that the analysis can be simplified to the analysis of $\bm{\kappa}$, $\bm{\varphi}$ and $\bm{\phi}(x)$ for $x<\tau$. 

\begin{theorem}
\label{th:virtual_reduced}
$\bm{\kappa}$, $\bm{\varphi}$ and $\bm{\phi}(x)$ for $x<\tau$ are characterized by \eqref{eq:phizvecth}-\eqref{eq:varphivecth}, with normalizing condition
\begin{align}
    1=\bm{\kappa} \bm{1} + \bm{\varphi} \bm{1} +\int_{z=0}^\tau \bm{\phi}(z) \dd{z} \bm{1}
\label{eq:norm2}    
\end{align}

\end{theorem}
\begin{table*}[t]
\begin{small}

\begin{align}
&\bm{\phi}(z)=
\bm{\kappa}  e^{\bm{G}z} \lambda
+\int_{x=0}^z \!\!\bm{\phi}(x)  e^{\bm{G}(z-x)} \lambda \dd{x}
+\int_{x=0}^{\tau-z} \!\!\!\bm{\phi}(x) 
\int_{y=0}^{z} e^{\bm{G}y} \bm{g}  (\bm{e_1}-\bm{e_2}) e^{\bm{G}(z-y)}\lambda \dd{y}  \dd{x} 
\nonumber\\&~~~
+\int_{x=\tau-z}^{\tau} \!\!\bm{\phi}(x) 
\int_{y=0}^{\tau-x} e^{\bm{G}y} \bm{g}  (\bm{e_1}-\bm{e_2}) e^{\bm{G}(z-y)}\lambda \dd{y}  \dd{x} 
+\left(\int_{x=0}^{\tau} \!\!\bm{\phi}(x)  \dd{x} + \bm{\varphi}\right) 
\int_{y=0}^z e^{\bm{G}y} \bm{g}   \bm{e_2} e^{\bm{G}(z-y)}\lambda  \dd{y} ,
\label{eq:phizvecth}
\end{align}

\begingroup
\begin{align}
\kappa_1={}& \bm{\kappa} \int_{u=0}^\tau e^{\bm{G}u} \bm{g} \left(1-e^{-\lambda (\tau-u)}\right) \dd{u}
+ \int_{x=0}^{\tau} \bm{\phi}(x) \int_{y=0}^{\tau-x} e^{\bm{G}y} \bm{g} \, (\bm{e_1}-\bm{e_2}) \int_{u=0}^{\tau-y} e^{\bm{G}u} \bm{g} \left(1 - e^{-\lambda(\tau-y-u)}\right) \dd{u} \, \dd{y} \, \dd{x}
\nonumber\\
&+\left(\int_{x=0}^{\tau} \!\!\bm{\phi}(x)  \dd{x} + \bm{\varphi}\right)
\int_{y=0}^{\tau} \!\! e^{\bm{G}y} \bm{g} \, \bm{e_2} \int_{u=0}^{\tau-y} \!\! e^{\bm{G}u} \bm{g} \left(1 - e^{-\lambda(\tau-y-u)}\right) \dd{u} \, \dd{y},
\label{eq:kappa1th}
\end{align}
\endgroup

\begingroup
\begin{align}
\kappa_2={}& \bm{\kappa}\left( \int_{u=0}^\tau e^{\bm{G}u} \bm{g}\, e^{-\lambda (\tau-u)} \dd{u} + e^{\bm{G}\tau}(-\bm{G})^{-1}\bm{g}\right)
\nonumber\\ &+ \int_{x=0}^{\tau} \bm{\phi}(x) \int_{y=0}^{\tau-x} e^{\bm{G}y}\bm{g}\,(\bm{e_1}-\bm{e_2}) \left( \int_{u=0}^{\tau-y} e^{\bm{G}u}\bm{g}\, e^{-\lambda(\tau-y-u)}\dd{u} + e^{\bm{G}(\tau-y)} (-\bm{G})^{-1}\bm{g} \right) \dd{y}\dd{x}
\nonumber\\
&+ \left(\int_{x=0}^{\tau} \!\!\bm{\phi}(x)\dd{x} + \bm{\varphi}\right) \left( \int_{y=0}^{\tau} e^{\bm{G}y} \bm{g}\, \bm{e_2} \left( \int_{u=0}^{\tau-y} e^{\bm{G}u}\bm{g}\, e^{-\lambda(\tau-y-u)}\dd{u} + e^{\bm{G}(\tau-y)} (-\bm{G})^{-1}\bm{g} \right) \dd{y}
\right.\nonumber\\ &\left.+ e^{\bm{G}\tau}(-\bm{G})^{-1}\bm{g}\,\bm{e_2}(-\bm{G})^{-1}\bm{g}\right),
\label{eq:kappa2th}
\end{align}
\endgroup

\begin{align}
\bm{\varphi}&=\bm{\kappa}  e^{\bm{G}\tau} (-\bm{G})^{-1} \lambda 
+
\int_{x=0}^{\tau} \!\!\bm{\phi}(x)  e^{\bm{G}(\tau-x)}  \dd{x}
(-\bm{G})^{-1} \lambda
+
\bm{\varphi} (-\bm{G})^{-1}  \lambda
\nonumber\\& 
+ 
\int_{x=0}^{\tau} \!\!\bm{\phi}(x) 
\int_{y=0}^{\tau-x} e^{\bm{G}y} \bm{g}  (\bm{e_1}-\bm{e_2}) e^{\bm{G}(\tau-y)} (-\bm{G})^{-1} \lambda  \dd{y} \dd{x} 
\nonumber\\& 
+ \left(\int_{x=0}^{\tau} \!\!\bm{\phi}(x)  \dd{x} + \bm{\varphi}\right)
\left(\int_{y=0}^\tau e^{\bm{G}y} \bm{g}   \bm{e_2}   e^{\bm{G}(\tau-y)} \dd{y}  (-\bm{G})^{-1} \lambda
+
 e^{\bm{G}\tau} (-\bm{G})^{-1} \bm{g}   \bm{e_2} (-\bm{G})^{-1} \lambda     
\right),
\label{eq:varphivecth}
\end{align}
\end{small}
\end{table*}
The proof of the theorem is provided in the appendix. 

\subsubsection{Nystr\"om discretization}
\label{sec:num1}

Theorem~\ref{th:virtual_reduced} is a system of Fredholm integral equations of the second kind on the bounded interval $[0,\tau)$ for the unknown density $\bm{\phi}(x)$, coupled with the finite-dimensional unknowns $\bm{\kappa}$ and $\bm{\varphi}$. Closed-form solutions are not available, and we resort to the Nystr\"om method \cite{atkinson1997,kress2014}, in which the integrals $\int_{x=0}^\tau \bm{\phi}(x) (\cdot) \dd{x}$ are replaced by a quadrature rule, turning the integral equations into a finite system of linear equations. We use the composite midpoint rule. The interval $[0,\tau)$ is divided into $M$ cells $\mathcal{C}_m = [(m-1)\delta, m\delta)$ of width $\delta = \tau/M$ with midpoints
\begin{align}
    x_m & = (m - \tfrac{1}{2})\, \delta, \quad m=1,\ldots,M,
\end{align}
and the quadrature weights are absorbed into the unknown cell masses $\bm{\hat\phi}_m = [\hat\phi_{1,m} ~~ \hat\phi_{2,m}] \approx \int_{x \in \mathcal{C}_m} \bm{\phi}(x) \dd{x}$. That is, every integral of the form $\int_{x=0}^{\tau} \bm{\phi}(x) \bm{F}(x,\cdot) \dd{x}$ in Theorem~\ref{th:virtual_reduced} is replaced by $\sum_{m=1}^{M} \bm{\hat\phi}_m \bm{F}(x_m,\cdot)$. For example, the second term of \eqref{eq:phizvecth} becomes $\sum_{m:\, x_m < z} \bm{\hat\phi}_m e^{\bm{G}(z-x_m)}\lambda$, and the third and fourth terms become sums over $m$ with $x_m < \tau - z$ and $x_m \geq \tau - z$, respectively. \chg{The discretized version of \eqref{eq:phizvecth} defines $\bm{\phi}(z)$ for every $z\in[0,\tau)$ as a piecewise continuous function, which jumps where $z$ crosses a midpoint $x_m$, and}
to close the system, this function is averaged over the cells, i.e., we set $\bm{\hat\phi}'_m = \int_{z \in \mathcal{C}_m} \bm{\phi}(z) \dd{z}$, $m=1,\ldots,M$, and we denote by $\bm{\kappa}'$ and $\bm{\varphi}'$ the left-hand sides of the discretized versions of \eqref{eq:kappa1th}-\eqref{eq:varphivecth}. 
The map
\begin{align}
\left( \bm{\hat\phi}_1,\ldots,\bm{\hat\phi}_M, \bm{\varphi}, \bm{\kappa} \right) \mapsto \left( \bm{\hat\phi}'_1,\ldots,\bm{\hat\phi}'_M, \bm{\varphi}', \bm{\kappa}' \right)
\label{eq:map}
\end{align}
is linear and, since it transports probability mass between $2M+4$ states, which we identify by $\mathcal{S}_{i,m}$ (for $i=1,2,\, m=1,\ldots,M$), $\mathcal{S}_{\varphi_1}$, $\mathcal{S}_{\varphi_2}$, 
$\mathcal{S}_{\kappa_1}$, $\mathcal{S}_{\kappa_2}$, 
it is represented by a stochastic matrix $\bm{P}$ of size $2M+4$. The Nystr\"om approximation of the virtual age distribution right before arrivals is the unique stationary vector
\begin{align}
    \bm{\pi} = \bm{\pi} \bm{P}, \quad \bm{\pi} \bm{1} = 1, \label{eq:stationary}
\end{align}
which is obtained by solving the linear system of size $2M+4$.

\paragraph*{Probabilistic interpretation}
The matrix $\bm{P}$ is exactly the transition probability matrix of a \emph{perturbed} version of the chain $Z_n$, in which, at every arrival epoch at which the server is busy and $\Theta(a_n^-) < \tau$, the virtual age is replaced by the midpoint of its cell before the chain evolves further. The perturbation acts on the chain $Z_n$ only. The \ac{API} distribution is obtained from Theorem~\ref{th:aoi} with the resulting discretized distribution (Section~\ref{sec:num2}). No perturbation is needed in the remaining states, since for $\Theta(a_n^-) > \tau$ the future evolution does not depend on the value of $\Theta(a_n^-)$, and for an idle system only whether $\Theta(a_n^-) \leq \tau$ matters.

\paragraph*{Computation of $\bm{P}$ via \acp{MRAMC}}
Each entry of $\bm{P}$ is a transition probability of the perturbed embedded chain and is therefore a (time-windowed) absorption probability of a two-regime \ac{MRAMC}, which we compute with the formulas of Section~\ref{subsection:MRAMC} rather than by evaluating the integrals of the discretized equations.
As an example, we present the \ac{MRAMC} and the absorption measure giving the transition probability from state $\mathcal{S}_{1,m}$ to $\mathcal{S}_{1,\ell}$,
\begin{align}
\label{eq:trjell}
  \mathop{\rm Pr}\big(&Y(a_{n+1}^-)=1,\Theta(a_{n+1}^-) \in \mathcal{C}_\ell
~|~Y(a_n^-)=1,\Theta(a_n^-) = x_m \big)
\end{align}
for $\ell=1,\ldots,M$. The \ac{MRAMC} characterizing \eqref{eq:trjell} has $I=2$ regimes, 5 transient states (referred to as $\mathrm{p}1$, $\mathrm{p}2$, $\mathrm{t}1$, $\mathrm{t}2$ and $idle$ in Fig.~\ref{fig:transitions}) and 5 absorbing states (one per transient state, representing the next arrival). It is defined as
$\bm{\beta}=[1~~0~~0~~0~~0]$, $\tau_1=\tau-x_m$,
$\bm{B}_1=\bm{B}_2=\lambda \bm{I}$,
\begin{align*}
\bm{A}_i &= \begin{bNiceArray}{cc|cc|c}[first-row,last-col]
\mathrm{p}1 & \mathrm{p}2 & \mathrm{t}1 & \mathrm{t}2 & idle & \\
\chi_1 & & \mu_1 \delta_{i1} & \mu_1 \delta_{i2} & & \mathrm{p}1 \\
& \chi_2 & \mu_2 \delta_{i1} & \mu_2 \delta_{i2} & & \mathrm{p}2 \\
& & \chi_1 & & \mu_1 & \mathrm{t}1 \\
& & & \chi_2 & \mu_2 & \mathrm{t}2 \\
& & & & -\lambda & idle \\
\CodeAfter \bhl{3}{6} \bhl{5}{6}
\end{bNiceArray} \quad i=1,2,
\end{align*}
where $\chi_i=-\lambda-\mu_i$ and $\delta_{ij}$ is the Kronecker delta.
The transition probability in \eqref{eq:trjell} is the probability that this \ac{MRAMC} gets absorbed in absorbing state $1$ (reachable from $\mathrm{p}1$, in which case the virtual age at the next arrival is $x_m + t$) during the time window $[\max((\ell-1)\delta - x_m,0), \ell\delta - x_m)$, which is empty for $\ell<m$, or in absorbing state $3$ (reachable from $\mathrm{t}1$, in which case the virtual age at the next arrival is $t$) during $[(\ell-1)\delta, \ell\delta)$. For a time window $[a,b)$ lying in regime $i$, the probability of absorption into absorbing state $j$ during the window is, by \eqref{xt2},
\begin{align}
\bm{\beta}_i \big( e^{\bm{A}_i (b - \tau_{i-1})} - e^{\bm{A}_i (a - \tau_{i-1})} \big) \bm{A}_i^{-1} (\bm{B}_i)_{:,j},
   \label{eq:windowabs}
\end{align}
and a window straddling $\tau_1$ is split in two. Transitions into the states $\mathcal{S}_{\varphi_i}$ correspond to absorption after time $\tau - x_m$ (from $\mathrm{p}1,\mathrm{p}2$) or after time $\tau$ (from $\mathrm{t}1,\mathrm{t}2$), transitions into $\mathcal{S}_{\kappa_1}$ and $\mathcal{S}_{\kappa_2}$ to absorption from state $idle$ before and after time $\tau$, respectively, and the remaining entries of the row follow in the same way. The rows of $\bm{P}$ for the states $\mathcal{S}_{\varphi_i}$ are obtained with $x_m$ replaced by $\tau$ (single regime, $\tau_1 = 0$), and the rows for the idle states $\mathcal{S}_{\kappa_1}$ and $\mathcal{S}_{\kappa_2}$ by starting the (single-regime) \ac{MRAMC} in state $\mathrm{t}1$ and $\mathrm{t}2$, respectively, since the tagged task starts service immediately.

\paragraph*{Convergence}
The convergence theory of the Nystr\"om method for Fredholm equations of the second kind \cite{atkinson1997,kress2014}, and its extension to eigenvalue problems of compact integral operators \cite{osborn1975,atkinson1975} \chg{show} that, for kernels that are smooth in the integration variable, the discretization error is of the order of the quadrature error incurred when the quadrature rule is applied to the kernel integrals. In our case, the cell-to-cell transition probabilities, viewed as functions of the starting point $x$ within a cell, are smooth, which suggests that the composite midpoint rule yields an error of $O(M^{-2})$. We do not prove this rate for the present scheme, in which the right-hand side is averaged over the cells and the unknown is an invariant distribution, but it is confirmed numerically in Section~\ref{sec:numerical}. We note that placing the cell masses at the left cell boundaries, i.e., using the rectangle rule, yields only first-order convergence, which we also observed numerically. \chg{We use the midpoint rule for two reasons. The kernel is only piecewise smooth in the integration variable, so a higher-order rule would need nodes adapted to its kinks to reach its nominal order. Moreover, the cell-averaged midpoint rule keeps the discretized operator a stochastic matrix.}

\begin{figure}[t]
\centering
\resizebox{0.8\linewidth}{!}{
\begin{tikzpicture}[node distance =4 cm]
\node[circle, draw] (p1) {$\mathrm{p}1$};

\foreach \from/\name in {p1/p2}
\node[circle, draw] (\name) [below of= \from] {$\mathrm{\name}$};

\foreach \from/\name in {p1/ti1,p2/ti2}
\node[circle, draw] (\name) [right of= \from, xshift=-1.0cm] {$\mathrm{\name}$};

\foreach \from/\name in {ti1/tb1,ti2/tb2}
\node[circle, draw] (\name) [right of= \from, xshift=-1.2cm] {$\mathrm{\name}$};

\foreach \from/\name in {tb1/n1,tb2/n2}
\node[circle, draw] (\name) [right of= \from, xshift=0.6cm] {$\mathrm{\name}$};

\node[circle, draw] (id) [below right of= n1, xshift=-5.2cm, yshift=0.6cm] {$idle$};

\coordinate (shift1) at (1.2,0.9);
\foreach \from in {p1}
\draw[-{Latex[length=3mm]}] (\from)  to node [above] {$\lambda$} ++(shift1);

\coordinate (shift2) at (1.2,-0.9);
\foreach \from in {p2}
\draw[-{Latex[length=3mm]}] (\from)  to node [below] {$\lambda$} ++(shift2);

\def\ox{-2.5cm}\def\oy{1.0cm}
\node [right of =p1,xshift=\ox,yshift=\oy] {$U$};
\node [right of =p2,xshift=\ox,yshift=-\oy] {$U$};

\coordinate (shift0) at (1.2,0);
\foreach \from in {n1}
\draw[-{Latex[length=3mm]}] (\from)  to node [above] {$\mu_1$} ++(shift0);

\foreach \from in {n2}
\draw[-{Latex[length=3mm]}] (\from)  to node [below] {$\mu_2$} ++(shift0);

\def\ox{-2.5cm}\def\oy{0cm}
\node [right of =n1,xshift=\ox,yshift=\oy] {$S$};
\node [right of =n2,xshift=\ox,yshift=-\oy] {$S$};

\def\yy{3.4cm}
\node [below of =p1,yshift=\yy-0.1cm] {$Y(0^-)\!=\! 1$};
\node [below of =p2,yshift=\yy-0.1cm] {$Y(0^-)\!=\! 2$};
\node [below of =ti1,yshift={\yy-0.4cm}] {$\begin{array}{c}Y(0^-)\!=\! 0 \\ \Theta(0^-)< \tau\end{array}$};
\node [below of =ti2,yshift={\yy-0.3cm}] {$\begin{array}{c}Y(0^-)\!=\! 0 \\ \Theta(0^-)\ge \tau\end{array}$};

\draw[-{Latex[length=3mm]}] (p1)  to node [above] {$\mu_1 h_{11}(t)$} (ti1);
\draw[-{Latex[length=3mm]}] (p1)  to node [pos=0.25,sloped,above] {$\mu_1  h_{12}(t)$} (ti2);

\draw[-{Latex[length=3mm]}] (p2)  to node [pos=0.25,sloped,below] {$\mu_2  h_{21}(t)$} (ti1);

\draw[-{Latex[length=3mm]}] (p2)  to node [below] {$\mu_2  h_{22}(t)$} (ti2);

\draw[-{Latex[length=3mm]}] (ti1)  to node [below] {$\mu_1$} (id);
\draw[-{Latex[length=3mm]}] (ti2)  to node [above] {$\mu_2$} (id);
\draw[-{Latex[length=3mm]}] (ti1)  to node [above] {$\lambda$} (tb1);
\draw[-{Latex[length=3mm]}] (ti2)  to node [below] {$\lambda$} (tb2);

\draw[-{Latex[length=3mm]}] (tb1)  to node [pos=0.44,above] {\scriptsize $\mu_1 \mathcal{I}(y\!+\!u\!<\!\tau)$} (n1);

\draw[-{Latex[length=3mm]},bend left] (tb1)  to node [pos=0.24,sloped,below] {\scriptsize $\mu_1 \mathcal{I}(y\!+\!u\!\ge\!\tau)$} (n2);

\draw[-{Latex[length=3mm]},bend right] (tb2)  to node [pos=0.24,sloped,above] {\scriptsize $\mu_2 \mathcal{I}(y\!+\!u\!<\!\tau)$} (n1);

\draw[-{Latex[length=3mm]}] (tb2)  to node [pos=0.44,below] {\scriptsize $\mu_2 \mathcal{I}(y\!+\!u\!\ge\!\tau)$} (n2);

\draw[-{Latex[length=3mm]}] (id)  to node [pos=0.4,sloped,below] {\scriptsize $\lambda \mathcal{I}(y\!+\!u\!+\!v\!<\!\tau)$} (n1);

\draw[-{Latex[length=3mm]}] (id)  to node [pos=0.4,sloped,above] {\scriptsize $\lambda \mathcal{I}(y\!+\!u\!+\!v\!\ge\!\tau)$} (n2);

\draw[pattern=north east lines, pattern color=red, draw=red, 
opacity=0.3, rounded corners=25pt]
(-0.8,-4.9) rectangle ++(1.8,5.8) ;
\node[below of= p1, yshift=2.0cm]  { $y$};

\filldraw[color=red,fill=red!20,fill opacity=0.3, rounded corners=25pt] (ti1) ++(-0.75,-4.9) rectangle ++(4.1,5.8);
\node[below of= ti1, xshift=1.2cm, yshift=2.0cm]  { $u$};

\filldraw[color=blue,fill=blue!20,fill opacity=0.3, rounded corners=25pt]  (id) ++(-0.95,-2.7) rectangle ++(3.9,5.8);
\node[above of= id,  xshift=0cm, yshift=-3.2cm]  { $v$};
\end{tikzpicture}	
}    
\caption{\ac{IAMC} representing the \ac{API} process associated with a tagged task}
\label{fig:IAMC}
\end{figure}
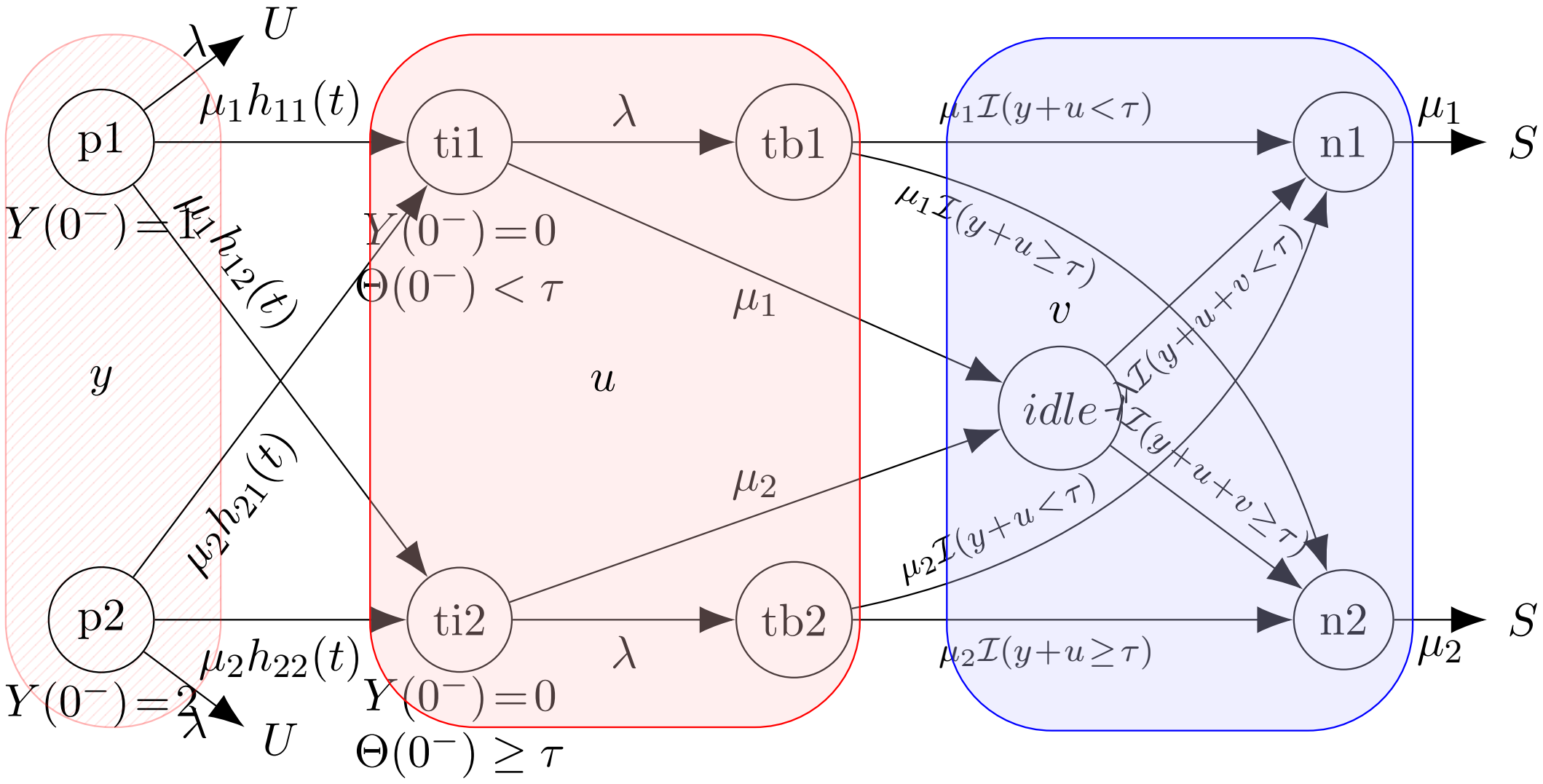

\subsection{Distribution of the \ac{API}}\label{sec:apidist}
The analytical method  we propose to compute the distribution of the \ac{API} is based on the \ac{AMC} approach which was first introduced in \cite{akar_gamgam_comlet23}. 
We adopt the same analysis approach for the age-based control system here. For this purpose, we first observe from Fig.~\ref{fig:deltatheta} that a single \ac{API} cycle (the blue part of a slanted line in Fig.~\ref{fig:deltatheta}) starts with the reception of a task \chg{result at the application} (i.e., completion of the service of a task) and continues until the reception of the next task.
The \ac{AMC} method is based on constructing an \ac{IAMC} $X(t), t \geq 0,$ which starts evolving at time $t=0$ with the generation of a tagged task which finds the system in $(Y(0^-),\Theta(0^-))= (i,x)$ for $i \in \{ 0,1,2\}$
and \chg{which describes} the system behavior until the reception of the next task after the tagged one. For a given tagged task it appears as a slanted line in Fig.~\ref{fig:deltatheta}. 
This \ac{IAMC} will first evolve until the reception of the tagged task (which occurs at the end of the red part of the slanted line) unless it is overwritten by another new task arrival, and then continue to evolve until the reception of the next task (represented by the blue part \chg{of} the slanted line).  
The \ac{IAMC} $X(t)$ describing this evolution is given in Fig.~\ref{fig:IAMC}, with states, for $\ell=1,2$: \chg{$\mathrm{p}\ell$} (the tagged task arrived while a previous task was being served at rate $\mu_\ell$), \chg{$\mathrm{ti}\ell$} and \chg{$\mathrm{tb}\ell$} (the tagged task is served at rate $\mu_\ell$ with an empty and a full buffer, respectively), $idle$ (the tagged task has been received and the system is idle), and \chg{$\mathrm{n}\ell$} (the tagged task has been received and the next task is served at rate $\mu_\ell$). The two absorbing states are $U$ (the tagged task is overwritten in the buffer) and $S$ (successful completion of the \ac{API} cycle).

If $Y(0^-)=0$ and $\Theta(0^-)<\tau$ (resp. \chg{$\Theta(0^-)\geq\tau$}), then the tagged task will start receiving service at mode-1 (resp. mode-2) in state $\mathrm{ti1}$ (resp. $\mathrm{ti2}$),
that is, the initial state of the \ac{IAMC} is $\mathrm{ti1}$ (resp. $\mathrm{ti2}$).
If $Y(0^-)=i$ ($i=1,2$), the initial state of the \ac{IAMC} is $\mathrm{p}i$,  the tagged task is buffered, however, it will be thrown away upon a new task arrival before the ongoing service completion. In this case, $X(t)$ gets absorbed in the unsuccessful absorbing state $U$. When service completes with the tagged task in the buffer, at time $t$, then the tagged task will receive service at mode-$j$ ($j=1,2$) with probabilities 
\begin{align}
h_{i1}(t)  & = \left\{ \begin{array}{cc}
   \int_0^{\tau-t} g_i(x) \dd{x}  & \text{if~} t \leq \tau,   \\
    0  &\text{if~}  t>\tau, 
\end{array} \right. 
h_{i2}(t) = 1-h_{i1}(t),
\end{align}
respectively, where
\begin{align}
g_i(x) & = \frac{\phi_i(x)}{\int_{y=0}^\infty \phi_i(y) \dd{y}}, \quad i \in \{1,2\}, ~ x \in[0,\infty),
\end{align}
is the density of $\Theta(a_n^-)$ given $Y(a_n^-)=i$, as $n \to \infty$.
The case when the tagged task is in the buffer is represented by  
the dotted red part of the slanted lines in Fig. \ref{fig:deltatheta}
and by
the hatched red group of states in Fig. \ref{fig:IAMC}. 

When the tagged task is in service at mode-$1$ (resp. mode-$2$),
represented by the red group of states in Fig. \ref{fig:IAMC}, the \ac{IAMC} can transition to state $idle$ with rate $\mu_1$ (resp. $\mu_2$) and to state $\mathrm{tb1}$ (resp. $\mathrm{tb2}$) with rate $\lambda$. 
Note that from the \chg{instant} the tagged task starts receiving service, the elapsed time $t$ of the \ac{IAMC} $X(t)$ coincides with the virtual age process (red part of the slanted lines in Fig. \ref{fig:deltatheta}) and from the \chg{instant the tagged task has been served} (blue group of states in Fig. \ref{fig:IAMC}) the elapsed time $t$ of the \ac{IAMC} $X(t)$ coincides with the \ac{API} process  (blue part of the slanted lines in Fig. \ref{fig:deltatheta}).

When $X(t)$ is in state $\mathrm{tb1}$, the \ac{IAMC} makes a transition to state $\mathrm{n1}$ with rate $\mu_1 \ind{t < \tau}$ and to state $\mathrm{n2}$ with rate $\mu_1 \ind{t \geq \tau}$. Similarly, from state $\mathrm{tb2}$ the transition rates to $\mathrm{n1}$ and $\mathrm{n2}$ are $\mu_2 \ind{t < \tau}$ and $\mu_2 \ind{t \geq \tau}$, and from state $idle$ they are $\lambda \ind{t < \tau}$ and $\lambda \ind{t \geq \tau}$. 
Finally, absorption into the successful absorbing state $S$ occurs when the next task \chg{result is received by the application}, which occurs with rates $\mu_1$ and $\mu_2$, from the states $\mathrm{n1}$ and $\mathrm{n2}$, respectively.

Fig. \ref{fig:IAMC} defines the sub-generator $\bm{A}(t)$ of the \ac{IAMC} $X(t)$, such that the quantities next to the arrows indicate the respective transition rates. 
The next theorem ties the distribution of the \ac{API} to the transient vector of the \ac{IAMC}, $X(t)$.
\begin{theorem}
\label{th:aoi}
The following identity relates the \ac{IAMC} $X(t)$ with the \ac{API} density
\begin{align}
    f_{\Delta}(x) = \frac{\Pr(X(x)\in \mathcal{S})}{\int_{y=0}^\infty \Pr(X(y)\in \mathcal{S}) \dd{y}},  \label{mainresult}
\end{align} 
where subset $\mathcal{S} = \{ idle,\mathrm{n1},\mathrm{n2} \}$ contains the states where the tagged task is not in the system any more (blue set of states in Fig. \ref{fig:IAMC}, blue part of slanted lines in Fig. \ref{fig:deltatheta}). The set $\mathcal{S}$ should not be confused with the absorbing state $S$ of the \ac{IAMC} or with the service times $S_i$. 
\end{theorem}
\begin{proof}
Each \ac{API} cycle starts with the reception of a task and ends with the reception of the next one, and each realization of $X(t)$ starts with the generation of a task and, if that task is not overwritten, evolves until the reception of the next task. Hence, whenever the \ac{API} value $x$ is visited in a cycle, a state in $\mathcal{S}$ is visited at time $x$ in the corresponding realization of $X(t)$. Formally, the \ac{API} process is regenerative with respect to task receptions, and by the renewal-reward theorem $f_{\Delta}(x) \dd{x}$ is the ratio of the expected time spent by $\Delta(t)$ in $[x,x+\dd{x})$ during a cycle to the expected cycle length. Every cycle is initiated by exactly one task that is not overwritten, and the realizations of $X(t)$ that are absorbed in $U$ contribute to neither the numerator nor the denominator. Hence, when $(Y(0^-),\Theta(0^-))$ is distributed according to the arrival-epoch distribution \eqref{jointdensity}, the numerator equals $\Pr(X(x) \in \mathcal{S}) \dd{x}$ up to the common factor given by the probability that a task is not overwritten, which cancels in the ratio and completes the proof.
\end{proof}

\subsection{Exact evaluation for the discretized virtual age distribution}
\label{sec:num2}

Theorem~\ref{th:aoi} provides an exact expression for the distribution of the \ac{API} via the \ac{IAMC} of Fig.~\ref{fig:IAMC} once the virtual age distribution right before a task arrival is known. The inhomogeneity of the \ac{IAMC} stems from the functions $h_{ij}(t)$ only, which are conditional distribution functions of the virtual age. We now show that, when the virtual age distribution is replaced by its Nystr\"om approximation $\bm{\pi}$ computed by \eqref{eq:stationary}, Theorem~\ref{th:aoi} can be evaluated \emph{exactly} with an \ac{MRAMC}, so that the overall procedure involves no approximation other than the quadrature rule of Section~\ref{sec:num1}.

Let $\hat P_i = \sum_{m=1}^M \hat\phi_{i,m} + \varphi_i$, $i=1,2$, denote the approximate probability that an arriving task finds the server busy in mode-$i$, which by PASTA is also the Nystr\"om approximation of the utilization $u_i$ in \eqref{eq:cost}. Since Nystr\"om approximation places the mass $\hat\phi_{i,m}$ at the midpoint $x_m$, the approximate conditional distribution function of the virtual age in mode-$i$ is a step function, and so is
\begin{align}
   \hat h_{i1}(t) & = \frac{1}{\hat P_i} \sum_{m: \, x_m \leq \tau - t} \hat\phi_{i,m}, \quad \hat h_{i2}(t) = 1 - \hat h_{i1}(t),
   \label{eq:hhat}
\end{align}
whose jumps are located at $t = \tau - x_m = (M - m + \tfrac12)\delta$, $m=1,\ldots,M$, i.e., on the grid shifted by half a cell. Consequently, the \ac{IAMC} of Fig.~\ref{fig:IAMC} with $h_{ij}$ replaced by $\hat h_{ij}$ is an \ac{MRAMC} with $I = M+2$ regimes and thresholds
\begin{align}
  \tau_r & = (r - \tfrac12) \delta, \quad r = 1, \ldots, M, \qquad \tau_{M+1} = \tau,
\end{align}
the last threshold accounting for the indicator functions $\ind{t<\tau}$ governing the transitions out of the states $\mathrm{tb1}$, $\mathrm{tb2}$ and $idle$. The regime boundaries $\tau_r$ are not decision thresholds. Only the last of them, $\tau_{M+1}$, equals the decision threshold $\tau$. The \ac{MRAMC} has 9 transient states
(ordered as $\mathrm{p1},\mathrm{p2},\mathrm{ti1},\mathrm{ti2},\mathrm{tb1},\mathrm{tb2},idle,\mathrm{n1},\mathrm{n2}$) and 2 absorbing states
(ordered as $U,S$), initial probability vector
\begin{align}
\bm{\beta}=\big[\hat P_1, \hat P_2, \kappa_1, \kappa_2, 0,0,0,0,0\big],
\label{eq:betaapi}
\end{align}
and in regime $r \in \{1,\ldots,M+2\}$ its characterizing matrices are given in \eqref{eq:ambm}, where 
\begin{align}
\hat h_{ij}^{(r)} = \hat h_{ij}(t)|_{\tau_{r-1} \leq t < \tau_r}
\label{eq:hr}
\end{align}
is the value of $\hat h_{ij}(t)$ in regime $r$.

\begin{table*}[t]
\begin{align}
\big[\, \bm{A}_r ~ \bm{B}_r \,\big] = \begin{bNiceArray}{cc|cc|cc|c|cc||cc}[first-row,last-col]
\mathrm{p}1 & \mathrm{p}2 & \mathrm{ti}1 & \mathrm{ti}2 & \mathrm{tb}1 & \mathrm{tb}2 & idle & \mathrm{n}1 & \mathrm{n}2 & U & S & \\
\chi_1 & & \mu_1 \hat h_{11}^{(r)} & \mu_1 \hat h_{12}^{(r)} & & & & & & \lambda & & \mathrm{p}1 \\
& \chi_2 & \mu_2 \hat h_{21}^{(r)} & \mu_2 \hat h_{22}^{(r)} & & & & & & \lambda & & \mathrm{p}2 \\
& & \chi_1 & & \lambda & & \mu_1 & & & & & \mathrm{ti}1 \\
& & & \chi_2 & & \lambda & \mu_2 & & & & & \mathrm{ti}2 \\
& & & & -\mu_1 & & & \mu_1 \ind{r\leq M+1} & \mu_1 \ind{r=M+2} & & & \mathrm{tb}1 \\
& & & & & -\mu_2 & & \mu_2 \ind{r\leq M+1} & \mu_2 \ind{r=M+2} & & & \mathrm{tb}2 \\
& & & & & & -\lambda & \lambda \ind{r\leq M+1} & \lambda \ind{r=M+2} & & & idle \\
& & & & & & & -\mu_1 & & & \mu_1 & \mathrm{n}1 \\
& & & & & & & & -\mu_2 & & \mu_2 & \mathrm{n}2 \\
\CodeAfter \bhl{3}{12} \bhl{5}{12} \bhl{7}{12} \bhl{8}{12}
\end{bNiceArray}
\label{eq:ambm}
\end{align}
\end{table*}

With $\bm{\beta}_r$ obtained from \eqref{betaevolution}, $\nu_r = \tau_r - \tau_{r-1}$ ($\tau_0 = 0$, {$\tau_{M+2} = \infty$}) and $\bm{1}_{\mathcal{S}}=(0,0,0,0,0,0,1,1,1)^T$ being the indicator column vector of $\mathcal{S} = \{idle, \mathrm{n1}, \mathrm{n2}\}$, Theorem~\ref{th:aoi} yields for $\tau_{r-1} \leq x < \tau_r$,
\begin{align}
f_{\Delta}(x)  & = 
c ~\bm{\beta}_r e^{\bm{A}_r (x - \tau_{r-1})} \bm{1}_{\mathcal{S}}, \label{eq:fdelta} \\
c &= \left(
\sum_{r=1}^{M+1} \bm{\beta}_r \left( e^{\bm{A}_r \nu_r} - \bm{I} \right) \bm{A}_r^{-1} \bm{1}_{\mathcal{S}} - \bm{\beta}_{M+2} \bm{A}_{M+2}^{-1} \bm{1}_{\mathcal{S}}\right)^{-1}
\end{align}
and, integrating \eqref{eq:fdelta} regime by regime, the mean \ac{API} and the \ac{AVP} are given in \eqref{eq:meanapi} and \eqref{eq:avp},
\begin{table*}[b]
\begin{small}
\begin{align}
\bar{\Delta} & = c \left(
\sum_{r=1}^{M+1} \bm{\beta}_r \Big( e^{\bm{A}_r \nu_r} \left( \nu_r \bm{A}_r^{-1} - \bm{A}_r^{-2} \right) + \bm{A}_r^{-2} + \tau_{r-1} \left( e^{\bm{A}_r \nu_r} - \bm{I} \right) \bm{A}_r^{-1} \Big) \bm{1}_{\mathcal{S}}
+ \bm{\beta}_{M+2} \left( \bm{A}_{M+2}^{-2} - \tau_{M+1} \bm{A}_{M+2}^{-1} \right) \bm{1}_{\mathcal{S}} 
\right)
, \label{eq:meanapi} \\
V(\eta) & = c \left(
\bm{\beta}_{r_\eta} e^{\bm{A}_{r_\eta} (\eta - \tau_{r_\eta - 1})} \left( e^{\bm{A}_{r_\eta} (\tau_{r_\eta} - \eta)} - \bm{I} \right) \bm{A}_{r_\eta}^{-1} \bm{1}_{\mathcal{S}} + \sum_{r=r_\eta+1}^{M+1} \bm{\beta}_r \left( e^{\bm{A}_r \nu_r} - \bm{I} \right) \bm{A}_r^{-1} \bm{1}_{\mathcal{S}} - \bm{\beta}_{M+2} \bm{A}_{M+2}^{-1} \bm{1}_{\mathcal{S}} \right), \label{eq:avp}
\end{align}
\end{small}
\end{table*}
where $r_\eta$ is the regime containing $\eta$, i.e., $\tau_{r_\eta - 1} \leq \eta < \tau_{r_\eta}$, and the first term of \eqref{eq:avp} is replaced by $-\bm{\beta}_{M+2} e^{\bm{A}_{M+2} (\eta - \tau_{M+1})} \bm{A}_{M+2}^{-1} \bm{1}_{\mathcal{S}}$ (and the sum is empty) when $\eta \geq \tau$.

The overall procedure is summarized in Algorithm~\ref{alg:main}.
Building $\bm{P}$ requires $O(M^2)$ matrix exponentials of size 5, solving \eqref{eq:stationary} costs $O(M^3)$ with a dense solver, and the second stage requires $O(M)$ matrix exponentials of size 9. As an indication, the $440$ runs of Algorithm~\ref{alg:main} with $M=50$ behind Fig.~\ref{fig:Example2a} (exponential and \ac{PH} service times) took \chg{$84$}~s in total in MATLAB R2024a on a desktop computer with an Intel i7-14700 processor, i.e., about $0.19$~s per run. For comparison, a simulation run with $10^6$ task arrivals takes about $2.6$~s on the same computer and estimates the mean \ac{API} with a 95\% confidence half-width of up to $0.5\%$, whereas the relative discretization error of Algorithm~\ref{alg:main} with $M=50$ is below $10^{-5}$ (Fig.~\ref{fig:Example0}). The analysis is therefore both faster and orders of magnitude more accurate. This matters for the bisection of Algorithm~\ref{alg:budget}, which compares nearby thresholds, and for small violation probabilities.

\begin{algorithm}[t]
\caption{Mean \ac{API}, \ac{AVP} and usage cost for a given threshold $\tau$}
\label{alg:main}
\begin{algorithmic}[1]
\Require $\lambda, \mu_1, \mu_2, c_1, c_2, \tau, M, \eta$
\State $\delta \gets \tau/M$, $x_m \gets (m-\frac12)\delta$, $m=1,\ldots,M$
\For{each of the $2M+4$ states 
}
    \State Build the two-regime \ac{MRAMC} of Fig.~\ref{fig:transitions} started from the state (with $\tau_1 = \tau - x_m$, $\tau_1=0$, or a single regime, as appropriate)
    \State Fill the corresponding row of $\bm{P}$ with the windowed absorption probabilities \eqref{eq:windowabs}
\EndFor
\State Solve $\bm{\pi} = \bm{\pi}\bm{P}$, $\bm{\pi}\bm{1}=1$ for $(\bm{\hat\phi}_m, \bm{\varphi}, \bm{\kappa})$; set $\hat P_i = \sum_m \hat\phi_{i,m} + \varphi_i$
\State $\bar{J} \gets c_1 \hat P_1 + c_2 \hat P_2$
\State Build the $(M+2)$-regime \ac{MRAMC} \eqref{eq:ambm} with $\hat h^{(r)}_{i1}$ from \eqref{eq:hr} and $\bm{\beta}$ from \eqref{eq:betaapi}; compute $\bm{\beta}_r$ via \eqref{betaevolution}
\State Compute $\bar{\Delta}$ and $V(\eta)$ from \eqref{eq:meanapi} and \eqref{eq:avp}
\Ensure $\bar{\Delta}, V(\eta), \bar{J}$
\end{algorithmic}
\end{algorithm}

\subsection{Benchmark policies and closed-form results}\label{sec:benchmarks}
\label{sec:bench}
The two age-oblivious benchmarks, \ac{EO} ($\tau=\infty$) and \ac{CO} ($\tau=0$), reduce to a single-server system with Poisson arrivals, a single overwrite buffer and non-preemptive service, for which no Fredholm equation is needed, since the server selection does not depend on the age. We state the result directly for a $\text{PH}(\bm{\alpha},\bm{S})$ service time of size $n$ with exit vector $\bm{s}=-\bm{S}\bm{1}$ (the exponential case being $n=1$, $\bm{S}=-\mu$), because the same result also covers the random selection benchmark introduced below and the \ac{PH} extension of Section~\ref{sec:ph}. For exponential service, this single-server system is the M/M/1/2* model studied in \cite{costa_etal_TIT16}, and for general service the stationary \ac{AoI} distribution of the non-preemptive \ac{LCFS} queue with one waiting position follows from the general formula of \cite{inoue_etal_TIT19}. We state Theorem~\ref{th:singleserver} because the rest of the paper uses its matrix-exponential form.

The occupancy process of the single-server system is the \ac{CTMC} $Z(t)$ on the $2n+1$ states $\{0\} \cup \{(1,k)\}_{k=1}^n \cup \{(2,k)\}_{k=1}^n$, where $0$ denotes an idle system and $(1,k)$ (resp. $(2,k)$) a busy server in phase $k$ with an empty (resp. full) buffer, with generator
\begin{align}
\bm{Q} & = \begin{bNiceArray}{c|c|c}[first-row,last-col]
0 & (1,\cdot) & (2,\cdot) & \\
-\lambda & \lambda \bm{\alpha} & & 0 \\
\bm{s} & \bm{S} - \lambda \bm{I} & \lambda \bm{I} & (1,\cdot) \\
& \bm{s}\bm{\alpha} & \bm{S} & (2,\cdot) \\
\CodeAfter \bhl{2}{4} \bhl{3}{4}
\end{bNiceArray} \label{eq:rmc}
\end{align}
and stationary vector $\bm{\pi} = [\pi_0 ~ \bm{\pi}_1 ~ \bm{\pi}_2]$. The utilization of the server is $u = 1-\pi_0$ and, by PASTA, $u$ is also the probability that an arriving task finds the server busy. Equivalently, since a regeneration cycle consists of one service time $S$ followed by an idle period that is zero if at least one arrival occurred during the service and $\text{Exp}(\lambda)$ otherwise, the throughput, i.e. the rate of processed tasks ($\Lambda$) is
\begin{align}
    \Lambda & = \frac{1}{\mathbb{E}[S] + \bm{\alpha}(\lambda \bm{I} - \bm{S})^{-1}\bm{s}/\lambda}, \quad u = \Lambda \, \mathbb{E}[S], \label{eq:throughput}
\end{align}
where $\mathbb{E}[S] = \bm{\alpha}(-\bm{S})^{-1}\bm{1}$ is the mean of the $\text{PH}(\bm{\alpha},\bm{S})$ service time and $\bm{\alpha}(\lambda \bm{I} - \bm{S})^{-1}\bm{s}$ is the probability of no arrival during a service time. 

The \ac{AMC} of Theorem~\ref{th:aoi} (in Fig. \ref{fig:IAMC}) specializes to a homogeneous \ac{AMC} with $4n+1$ transient states, ordered as $\mathrm{p}$ (tagged task buffered, $n$ phases), $\mathrm{ti}$ (tagged task in service, buffer empty, $n$ phases), $\mathrm{tb}$ (tagged task in service, buffer full, $n$ phases), $idle$, $\mathrm{n}$ (next task in service, $n$ phases), with sub-generator
\begin{align}
\bm{A} & = \begin{bNiceArray}{c|c|c|c|c}[first-row,last-col]
\mathrm{p} & \mathrm{ti} & \mathrm{tb} & idle & \mathrm{n} & \\
\bm{S}\!-\!\lambda\bm{I} & \bm{s}\bm{\alpha} & & & & \mathrm{p} \\
& \bm{S}\!-\!\lambda\bm{I} & \lambda \bm{I} & \bm{s} & & \mathrm{ti} \\
& & \bm{S} & & \bm{s}\bm{\alpha} & \mathrm{tb} \\
& & & -\lambda & \lambda \bm{\alpha} & idle \\
& & & & \bm{S} & \mathrm{n} \\
\CodeAfter \bhl{2}{6} \bhl{3}{6} \bhl{4}{6} \bhl{5}{6}
\end{bNiceArray}
\label{eq:ssamc}
\end{align}
initial vector $\bm{\sigma} = [\bm{\pi}_1 + \bm{\pi}_2 ~~ \pi_0 \bm{\alpha} ~~ \bm{0} ~~ 0 ~~ \bm{0}]$, $\mathcal{S} = \{ idle,\mathrm{n} \}$ and indicator vector $\bm{1}_{\mathcal{S}} = [\bm{0}^T ~ \bm{0}^T ~ \bm{0}^T ~ 1 ~ \bm{1}^T]^T$.
\begin{theorem}
\label{th:singleserver}
For the single-server system, 
\begin{align}
   f_{\Delta}(x) & = c  \bm{\sigma} e^{\bm{A}x} \bm{1}_{\mathcal{S}} , \qquad
   \bar{\Delta} =  c  \bm{\sigma} \bm{A}^{-2} \bm{1}_{\mathcal{S}}, \nonumber \\
   V(\eta) & = - c \bm{\sigma} \bm{A}^{-1} e^{\bm{A}\eta} \bm{1}_{\mathcal{S}}, \label{eq:ssclosed}
\end{align}
with normalizing constant $c=(-\bm{\sigma}\bm{A}^{-1}\bm{1}_{\mathcal{S}})^{-1}$. 
\end{theorem}
\begin{proof}
\eqref{eq:ssclosed} follow from Theorem~\ref{th:aoi} with $\bm{A}(t) \equiv \bm{A}$. 
\end{proof}
\begin{corollary}[Exponential service]
\label{cor:exp}
For exponential service times with rate $\mu$, 
we have $u = (\rho + \rho^2)/D$,
\begin{align}
   \bar{\Delta} & = \frac{1}{\lambda} + \frac{\mu+2\lambda}{(\lambda+\mu)^2} + \frac{2\lambda^2}{\mu(\lambda^2+\lambda\mu+\mu^2)}, \label{eq:expmean}
\end{align}
with $\rho = \lambda/\mu$, $D = 1+\rho+\rho^2$, 
and, for $\rho \neq 1$,
\begin{align}
 V(\eta) & = \frac{e^{-\lambda \eta}}{1-\rho}
+ e^{-(\lambda+\mu)\eta}\left[\frac{3+\rho}{D} + \frac{\rho}{D}\mu \eta\right] \nonumber \\
 & \quad + e^{-\mu \eta}\left[\frac{\rho^3-\rho+3}{D(\rho-1)} + \frac{\rho(2+\rho)}{D}\mu \eta\right], \label{eq:expavp}
\end{align}
whereas for $\rho = 1$, $V(\eta) = e^{-2\mu\eta}\left(\tfrac{4}{3}+\tfrac{\mu \eta}{3}\right) + e^{-\mu \eta}\left(2\mu \eta - \tfrac{1}{3}\right)$. Moreover, $\bar{\Delta}$ in \eqref{eq:expmean} is strictly decreasing in $\mu$ for every $\lambda > 0$. 
\end{corollary}

\begin{proof}
For exponential service times with rate $\mu$, $\bm{S}=-\mu$, $\bm{s}=\mu$, $\bm{\alpha}=1$, and $\bm{A}$ in \eqref{eq:ssamc} simplifies to a $5 \times 5$ upper triangular matrix. As a result \eqref{eq:ssclosed} simplifies to \eqref{eq:expmean} and \eqref{eq:expavp}. 
The last statement of the corollary follows since the derivative of \eqref{eq:expmean} with respect to $\mu$ is a ratio of polynomials in $(\lambda,\mu)$ whose numerator has all coefficients negative.
\end{proof}

Corollary~\ref{cor:exp} shows that, for exponential service, \ac{CO} has a smaller mean \ac{API} than \ac{EO} whenever $\mu_2 > \mu_1$, irrespective of the costs. We also verified numerically that $V(\eta)$ in \eqref{eq:expavp} is decreasing in $\mu$ for all $\eta$. The following lemma settles the ordering of the costs.

\begin{lemma}
\label{lem:costorder}
If $S_2$ is stochastically smaller than $S_1$, 
then $\Lambda_{\text{CO}} \geq \Lambda_{\text{EO}}$ and, under \eqref{eq:tradeoff}, $\bar{J}_{\text{CO}} > \bar{J}_{\text{EO}}$.
\end{lemma}
\begin{proof}
Let $g(x) = x + e^{-\lambda x}/\lambda$, which is increasing on $[0,\infty)$. 
If $S_2$ is stochastically smaller than $S_1$,  then
$\mathbb{E}[g(S_2)] \leq \mathbb{E}[g(S_1)]$. 
By \eqref{eq:throughput}, $\Lambda = 1/\mathbb{E}[g(S)]$, which gives the first statement,  and $\bar{J}_{\text{CO}} = c_2 u_2 = (c_2/\mu_2) \Lambda_{\text{CO}} > (c_1/\mu_1) \Lambda_{\text{EO}} = \bar{J}_{\text{EO}}$ by \eqref{eq:tradeoff}.
\end{proof}

\begin{remark}[When is the trade-off non-trivial?]
\label{rem:nontrivial}
Problem \eqref{optimization} is of interest only when \ac{CO} is fresher than \ac{EO} in the chosen metric at a higher cost. Otherwise \ac{EO} is trivially optimal. Condition \eqref{eq:tradeoff} with Lemma~\ref{lem:costorder} guarantees the cost ordering, and Corollary~\ref{cor:exp} guarantees the freshness ordering of the \ac{EO} and \ac{CO} policies for exponential service. For general \ac{PH} service a faster server in the mean need not be fresher. With $\lambda = 1$, an exponential edge server with mean $1$ has $(\bar{\Delta}_{\text{EO}}, V_{\text{EO}}(2)) = (2.42, 0.53)$, whereas a hyperexponential cloud server with mean $0.25$ and coefficient of variation $7.9$ (mean $10$ w.p.\ $0.02$, mean $0.051$ otherwise) has $\bar{\Delta}_{\text{CO}} = 2.79 > \bar{\Delta}_{\text{EO}}$ but $V_{\text{CO}}(2) = 0.27 < V_{\text{EO}}(2)$, so the two metrics may even order the benchmarks oppositely. In the \ac{PH} case the ordering is therefore checked in closed form with Theorem~\ref{th:singleserver}.
\end{remark}

In addition to \ac{EO} and \ac{CO}, we consider the age-oblivious \ac{RS} policy, in which each task is processed by the cloud with probability $q$ and by the edge otherwise, independently of the age. Unlike \ac{EO} and \ac{CO}, \ac{RS} can meet any budget $b \in (\bar{J}_{\text{EO}},\bar{J}_{\text{CO}})$ by a suitable choice of $q$. \ac{RS} is the single-server system of Theorem~\ref{th:singleserver} with the mixture service time $\text{PH}\big([(1-q)\bm{\alpha}_1 ~~ q \bm{\alpha}_2], \text{diag}(\bm{S}_1,\bm{S}_2)\big)$, with $u_i$ obtained by summing $\bm{\pi}_1+\bm{\pi}_2$ over the phases of server~$i$, so that its performance and cost are available in closed form for any $q$, and the value $q_b$ meeting a budget $b$ is found by bisection on $q$. \ac{RS} meets the budget at the task time scale, but spends it without regard to the current age, whereas the threshold policy spends the cloud budget precisely when the \ac{API} is large, which is where a fast service removes the most age. We note that queue-length-based policies, such as those of the classical two-server literature \cite{lin_kumar1984}, have no counterpart here. The buffer is always empty at the instant a task enters service, so that the \ac{API} is the only state information available at a decision epoch, and the comparison with \ac{RS} isolates the value of this single piece of information.

\subsection{Threshold selection for a given budget}
\label{sec:alg2}
Algorithm~\ref{alg:budget} summarizes the procedure we use for solving \eqref{optimization}. It is identical for exponential and \ac{PH} service times, since Algorithm~\ref{alg:main} and Theorem~\ref{th:singleserver} only differ in the block matrices they are fed with. \begin{remark}[Scope of the optimization and basis of Algorithm~\ref{alg:budget}]
\label{rem:bisection}
Blending the two servers is of interest only when \ac{CO} is both costlier and fresher than \ac{EO} in the chosen metric, i.e., when $\bar{J}_{\text{CO}} > \bar{J}_{\text{EO}}$ and $\Psi_{\text{CO}} < \Psi_{\text{EO}}$. \chg{The first condition holds under \eqref{eq:tradeoff} by Lemma~\ref{lem:costorder} when $S_2$ is stochastically smaller than $S_1$, in particular for exponential service with $\mu_2>\mu_1$. For exponential service, the second condition holds by Corollary~\ref{cor:exp} for the mean \ac{API} and by the numerical observation after Corollary~\ref{cor:exp} for the \ac{AVP},} but not necessarily for \ac{PH} service times (Remark~\ref{rem:nontrivial}). Both conditions are therefore checked in closed form with Theorem~\ref{th:singleserver} before the optimization. If either of them fails, blending the two servers is not guaranteed to improve on the better of \ac{EO} and \ac{CO} within the budget. In that case, we evaluate $\bar{J}(\tau)$ and $\Psi(\tau)$ with Algorithm~\ref{alg:main} on a grid of thresholds and compare the best feasible threshold with that benchmark. When both hold, the quantities $u_i$, $\bar{\Delta}$ and $V(\eta)$ depend continuously on $\tau$ and tend to their \ac{CO} (resp.\ \ac{EO}) values as $\tau \to 0$ (resp.\ $\tau \to \infty$). Hence, by the intermediate value theorem, for every budget $b \in (\bar{J}_{\text{EO}}, \bar{J}_{\text{CO}})$ there exists a threshold $\tau_b$ with $\bar{J}(\tau_b) = b$. In all the numerical examples we have carried out, $\bar{J}(\tau)$ was decreasing and $\bar{\Delta}(\tau)$, $V_\tau(\eta)$ were increasing in $\tau$, without discontinuities. Under this monotonicity, $\tau_b$ is unique, it solves \eqref{optimization}, and Algorithm~\ref{alg:budget} finds it by bisection on $\bar{J}(\tau) - b$. We do not have a proof of monotonicity, and a sample-path argument fails because the system with the smaller threshold completes a task earlier, after which the next task may find a small \ac{API} and be assigned to the edge server, temporarily reversing the \ac{API} ordering. Should monotonicity fail in a given scenario, a two-stage procedure applies, which first evaluates $\bar{J}(\tau)$ and $\Psi(\tau)$ on a coarse grid of thresholds to locate the interval(s) where the budget is met and $\Psi$ is smallest, and then bisects within them. We did not need the two-stage procedure in any of our numerical studies.
\end{remark}
\begin{algorithm}[t]
\caption{Threshold meeting a usage cost budget $b$}
\label{alg:budget}
\begin{algorithmic}[1]
\Require $\lambda$, $(\bm{\alpha}_i,\bm{S}_i)_{i=1,2}$, $c_1,c_2$, $b$, $\eta$, $M$, tolerance $\epsilon$
\State Compute $\bar{J}_{\text{EO}}$, $\bar{J}_{\text{CO}}$ by Theorem~\ref{th:singleserver}; \Return infeasible if $b < \bar{J}_{\text{EO}}$, \ac{EO} if $b = \bar{J}_{\text{EO}}$, \ac{CO} if $b \geq \bar{J}_{\text{CO}}$
\State $\tau_{\text{lo}} \gets 0$, $\tau_{\text{hi}} \gets 1/\lambda$; double $\tau_{\text{hi}}$ until $\bar{J}(\tau_{\text{hi}}) \leq b$
\State Bisect on $[\tau_{\text{lo}},\tau_{\text{hi}}]$ for the root of $\bar{J}(\tau) - b$, each evaluation of $\bar{J}(\tau)$ by Algorithm~\ref{alg:main}, until $\tau_{\text{hi}} - \tau_{\text{lo}} \leq \epsilon$
\Ensure $\tau_b = (\tau_{\text{lo}}+\tau_{\text{hi}})/2$ and $\bar{\Delta}(\tau_b)$, $V_{\tau_b}(\eta)$ from Algorithm~\ref{alg:main}
\end{algorithmic}
\end{algorithm}
Each bisection step costs one run of Algorithm~\ref{alg:main}. With $\epsilon = 10^{-4}/\lambda$, about $20$ runs are needed.

\section{Extension to Phase-Type Service Times}
\label{sec:ph}
The exponential service time assumption is convenient but restrictive. In the hybrid edge/cloud setting, the cloud service time is naturally the sum of a communication delay (uploading the task input and downloading the result) and a processing time, i.e., a hypoexponential random variable when both components are exponential, while inference on a dedicated edge accelerator typically has low variability and is better modeled by an Erlang distribution. Both are \ac{PH} distributions, and the family of \ac{PH} distributions is dense in the set of distributions on the positive half-line \cite{neuts81}. We now describe how the methodology of Section~\ref{sec:analytical} extends to \ac{PH} service times with only notational changes.

Let the service time at server~$i$, $i=1,2$, be $\text{PH}(\bm{\alpha}_i,\bm{S}_i)$ of order $n_i$, with exit vector $\bm{s}_i = -\bm{S}_i \bm{1}$. The exponential case corresponds to $n_i = 1$, $\bm{S}_i = -\mu_i$. The required changes are as follows.

\paragraph{State at arrival epochs} The evolution after an arrival now depends on the phase of the ongoing service, so that the embedded chain becomes $Z_n = (Y(a_n^-), \Phi(a_n^-), \Theta(a_n^-))$, where $\Phi(t)$ is the phase of the service in progress, and the densities $\phi_i(x)$, $i=1,2$, become $1 \times n_i$ row-vector densities $\bm{\phi}_i(x) = [\phi_{i,1}(x) ~ \cdots ~ \phi_{i,n_i}(x)]$ with $\phi_{i,k}(x)$ the joint density of $\Theta(a_n^-)$ and the event $\{Y(a_n^-)=i, \Phi(a_n^-)=k\}$. The idle states carry no phase, so $\bm{\kappa}$ is unchanged, and $\bm{\varphi}$ becomes a $1 \times (n_1+n_2)$ vector. Theorem~\ref{th:kernel} holds verbatim on the state space $\mathcal{E} = \big(\{0\} \cup \{(i,k)\}_{i=1,2,\, k=1,\ldots,n_i}\big) \times [0,\infty)$.

\paragraph{Fredholm system} Corollary~\ref{th:virtual} and Theorem~\ref{th:virtual_reduced} hold with $\bm{\phi}(x) = [\bm{\phi}_1(x) ~ \bm{\phi}_2(x)]$ of size $1 \times (n_1+n_2)$ and the substitutions
\begin{align}
\bm{G} & \to \begin{bmatrix} \bm{S}_1 - \lambda \bm{I} & \\ & \bm{S}_2 - \lambda \bm{I} \end{bmatrix}, \quad
\bm{g} \to \begin{bmatrix} \bm{s}_1  \\\bm{s}_2 \end{bmatrix}, \label{eq:phsubst} \\
\nonumber 
\bm{e_1} & \to \begin{bmatrix} \bm{\alpha}_1 & \bm{0}  \end{bmatrix}, 
\bm{e_2} \to \begin{bmatrix}  \bm{0} & \bm{\alpha}_2 \end{bmatrix}, 
\bm{\kappa} \to \begin{bmatrix} \kappa_1 \bm{\alpha}_1 & \kappa_2 \bm{\alpha}_2 \end{bmatrix}.
\end{align}
The substitutions for $\bm{e_1}$, $\bm{e_2}$ express that, whichever server completes the ongoing service, the tagged task starts service at mode-$j$ in a phase drawn from $\bm{\alpha}_j$, and the substitution for $\bm{\kappa}$ expresses the same for a tagged task finding the system idle. The threshold structure of the equations, which is governed by the virtual age only, is unaffected.
\paragraph{\acp{MRAMC}} In the \ac{MRAMC} of Fig.~\ref{fig:transitions}, each of the states $\mathrm{p}i$ and $\mathrm{t}i$ becomes a block of $n_i$ phases ($i=1,2$). This way the size of the \ac{MRAMC} becomes $2(n_1+n_2)+1$. 
When the row of $\bm{P}$ that belongs to mode $i$ and phase $k$ is computed, the chain starts in phase $k$ of block $\mathrm{p}i$. When the tagged task finds the system idle, the chain starts in block $\mathrm{t}j$ with the initial vector $\bm{\alpha}_j$. Inside the blocks $\mathrm{p}i$ and $\mathrm{t}i$, the transitions are governed by $\bm{S}_i-\lambda\bm{I}$, and every transient state is absorbed at rate $\lambda$ by the next arrival. A service completion in block $\mathrm{p}i$ starts the tagged task in block $\mathrm{t}j$ with the rate matrix $\bm{s}_i\bm{\alpha}_j$ ($i,j=1,2$), under the age conditions of Fig.~\ref{fig:transitions}. A service completion in block $\mathrm{t}i$ leads to $idle$ with the rate vector $\bm{s}_i$. 

Similar block extensions apply to the \ac{IAMC} of Fig.~\ref{fig:IAMC}. The states  $\mathrm{ti}i$, $\mathrm{tb}i$ and $\mathrm{n}i$ become blocks of $n_i$ phases in the same way 
as in Fig.~\ref{fig:transitions}, \chg{whereas the blocks $\mathrm{p}i$ must carry both the phase of the ongoing service at the arrival of the tagged task, on which the functions $h_{ij}(t)$ are conditioned, and the current phase of the ongoing service.} Each block $\mathrm{p}i$ thus has $n_i^2$ states, and the \ac{IAMC} has $(n_1^2+n_2^2)+3(n_1+n_2)+1$ states.

Specifically, let $\bm{g}_i(x)$ be the column vector, whose $k$th element is 
\begin{align}
[\bm{g}_i]_k(x) \dd{x} = \lim_{n\to\infty} \Pr \big(\Theta(a_n^-) \in \dd{x} \,|\, Y(a_n^-)=i, \Phi(a_n^-)=k \big)
\end{align}
and 
\begingroup
\begin{align*}
\bm{h}_{i1}(t) = \begin{cases} \int_0^{\tau-t} \bm{g}_i(x)\dd{x}, & t \leq \tau, \\ \bm{0}, & t>\tau, \end{cases} \qquad
\bm{h}_{i2}(t) = \bm{1}-\bm{h}_{i1}(t).
\end{align*}
\endgroup

The initial probability vector inside block $\mathrm{p}i$ is the row vector of the probabilities that the tagged task finds server~$i$ busy in phase $k$, $k=1,\ldots,n_i$, multiplied by $\bm{M}_i$. This places the probability of phase $k$ on the pair $(k,k)$ formed by the phase at the arrival and the current phase. The initial probability vector inside block $\mathrm{ti}i$ is $\kappa_i\bm{\alpha}_i$. Here, $\bm{e}_k$ is the $k$th unit row vector of size $n_i$, not to be confused with $\bm{e_1}$ and $\bm{e_2}$ of Corollary~\ref{th:virtual}, and $\bm{M}_i=\begin{bmatrix}\bm{e}_1^T \bm{e}_1 & \cdots & \bm{e}_{n_i}^T \bm{e}_{n_i}\end{bmatrix}$ is of size $n_i\times n_i^2$. 
Transitions inside the blocks 
$\mathrm{p}i$ are characterized by matrix $\bm{I}\otimes\bm{S}_i$,
inside the blocks 
$\mathrm{ti}i$, $\mathrm{tb}i$ and $\mathrm{n}i$ by matrix $\bm{S}_i$ ($i=1,2$). 
Transitions from block $\mathrm{p}i$ to $\mathrm{ti}j$
are characterized by matrix $(\bm{h}_{ij}(t) \!\otimes\! \bm{s}_i) \bm{\alpha}_j$,  
from block $\mathrm{tb}i$ to $\mathrm{n}j$
by matrix $\bm{s}_i \bm{\alpha}_j$ ($i,j=1,2$)
together with the appropriate age conditions. The transitions from block $\mathrm{ti}i$ to $idle$ are governed by the vector $\bm{s}_i$, those from block $\mathrm{ti}i$ to $\mathrm{tb}i$ by the matrix $\lambda \bm{I}$, and those from $idle$ to $\mathrm{n}i$ by the vector $\lambda\bm{\alpha}_i$, together with the appropriate age conditions.
\paragraph{Nystr\"om discretization} \chg{The cell masses become $1 \times (n_1+n_2)$ vectors $\bm{\hat\phi}_m=[\bm{\hat\phi}_{1,m},\bm{\hat\phi}_{2,m}]$. Similarly, $\bm{\varphi}=[\varphi_1,\varphi_2]$ becomes the $1\times(n_1+n_2)$ vector $\bm{\varphi}=[\bm{\varphi}_1,\bm{\varphi}_2]$, and the stochastic matrix $\bm{P}$ has size $(n_1+n_2)(M+1)+2$.}

$\hat h_{i1}(t)$ in \eqref{eq:hhat} are replaced by vector
\begingroup
\begin{align}
\big[\bm{\hat h}_{i1}(t)\big]_k &= \frac{1}{[\bm{\hat P}_i]_k} \sum_{m\leq \hat{m}(t)} \big[\bm{\hat\phi}_{i,m}\big]_k, \quad k=1,\ldots,n_i, \nonumber\\
\bm{\hat h}_{i2}(t) &= \bm{1}-\bm{\hat h}_{i1}(t), \nonumber
\end{align}
\endgroup
so that the $k$th entry of $\bm{\hat h}_{i1}(t)$ is the conditional probability that the virtual age at the arrival of the tagged task is at most $\tau-t$, given mode $i$ and phase $k$. Here, \chg{$\hat{m}(t)=\max\{m: x_m \leq \tau - t\}$, with $\hat m(t)=0$ and an empty sum when $x_1>\tau-t$,} and
$\bm{\hat P}_i = \sum_{m=1}^M \bm{\hat\phi}_{i,m} + \bm{\varphi}_i$.
The 9 blocks of the \ac{MRAMC} 
are ordered as $\mathrm{p}1,\mathrm{p}2,\mathrm{ti}1,\mathrm{ti}2,\mathrm{tb}1,\mathrm{tb}2,idle,\mathrm{n}1,\mathrm{n}2$ and 
the associated initial probability vector is
\begin{align}
\bm{\beta}=\big[\bm{\hat P}_1 \bm{M}_1, \bm{\hat P}_2 \bm{M}_2, \kappa_1 \bm{\alpha}_1, \kappa_2 \bm{\alpha}_2, \bm{0},\bm{0},0,\bm{0},\bm{0}\big].
\label{eq:betaapivec}
\end{align}
The characterizing matrices of the \ac{MRAMC} in \eqref{eq:ambmvec}, with $\bm{\hat h}_{ij}^{(r)}=\bm{\hat h}_{ij}(t)$ for $\tau_{r-1}\leq t < \tau_r$, are obtained from \eqref{eq:ambm} by similar \ac{PH} extension.  
\begin{table*}[t]
\begin{scriptsize}
\setlength{\arraycolsep}{2pt}
\begin{align}
\big[\, \bm{A}_r ~ \bm{B}_r \,\big] = \begin{bNiceArray}{cc|cc|cc|c|cc||cc}[first-row,last-col]
\mathrm{p}1 & \mathrm{p}2 & \mathrm{ti}1 & \mathrm{ti}2 & \mathrm{tb}1 & \mathrm{tb}2 & idle & \mathrm{n}1 & \mathrm{n}2 & U & S & \\
\bm{I}\!\otimes\!\bm{S}_1\!-\!\lambda \bm{I} & & (\bm{\hat h}_{11}^{(r)} \!\otimes\! \bm{s}_1) \bm{\alpha}_1 & (\bm{\hat h}_{12}^{(r)} \!\otimes\! \bm{s}_1) \bm{\alpha}_2 & & & & & & \lambda\bm{1} & & \mathrm{p}1 \\
& \bm{I}\!\otimes\!\bm{S}_2\!-\!\lambda \bm{I} & (\bm{\hat h}_{21}^{(r)} \!\otimes\! \bm{s}_2) \bm{\alpha}_1 & (\bm{\hat h}_{22}^{(r)} \!\otimes\! \bm{s}_2) \bm{\alpha}_2 & & & & & & \lambda\bm{1} & & \mathrm{p}2 \\
& & \bm{S}_1\!-\!\lambda \bm{I} & & \lambda \bm{I} & & \bm{s}_1 & & & & & \mathrm{ti}1 \\
& & & \bm{S}_2\!-\!\lambda \bm{I} & & \lambda \bm{I} & \bm{s}_2 & & & & & \mathrm{ti}2 \\
& & & & \bm{S}_1 & & & \bm{s}_1 \bm{\alpha}_1\ind{r\!\leq\! M\!+\!1} & \bm{s}_1 \bm{\alpha}_2\ind{r\!=\!M\!+\!2} & & & \mathrm{tb}1 \\
& & & & & \bm{S}_2 & & \bm{s}_2\bm{\alpha}_1 \ind{r\!\leq\! M\!+\!1} & \bm{s}_2 \bm{\alpha}_2 \ind{r\!=\!M\!+\!2} & & & \mathrm{tb}2 \\
& & & & & & -\lambda & \lambda \bm{\alpha}_1 \ind{r\!\leq\! M\!+\!1} & \lambda \bm{\alpha}_2 \ind{r\!=\!M\!+\!2} & & & idle \\
& & & & & & & \bm{S}_1 & & & \bm{s}_1 & \mathrm{n}1 \\
& & & & & & & & \bm{S}_2 & & \bm{s}_2 & \mathrm{n}2 \\
\CodeAfter \bhl{3}{12} \bhl{5}{12} \bhl{7}{12} \bhl{8}{12}
\end{bNiceArray}
\label{eq:ambmvec}
\end{align}
\end{scriptsize}
\end{table*}
Algorithm~\ref{alg:main} applies without further change. The \ac{PH} representation of the service times enters the computations only through $(\bm{\alpha}_i,\bm{S}_i)$, and the second-order convergence of the midpoint rule is preserved, as confirmed in Section~\ref{sec:numerical}.
\section{Numerical Results}
\label{sec:numerical}
We illustrate the proposed framework with a case study mimicking a real-time inference offloading scenario, in which a stream of sensing tasks (e.g., camera frames requiring object or anomaly detection) must be processed either by a lightweight model running on a resource-constrained edge accelerator, or by a larger model running on a cloud \ac{GPU} server reached over a communication network.
Such age-driven offloading of real-time \ac{IoT} tasks to edge servers is studied in \cite{li_etal_iotj21}. We adopt the following illustrative parameters with the time unit set to $100$~ms.
\begin{itemize}
    \item Task arrival rate $\lambda = 1$ (mean inter-arrival time $100$~ms), unless otherwise stated.
    \item Mean edge service time $1/\mu_1 = 1$ ($100$~ms), reflecting a heavily loaded, resource-constrained accelerator, and mean cloud service time $1/\mu_2 = 0.25$ ($25$~ms), reflecting a faster shared \ac{GPU} service reached over a low-latency network.
    \item Usage cost rates $c_1 = 1$ and $c_2 = 10$, i.e., the cost per processed task, $c_i/\mu_i$, is $2.5$ times larger at the cloud than at the edge, cf.~\eqref{eq:tradeoff}.
    \item Age threshold for the \ac{AVP}: $\eta = 2$ ($200$~ms).
\end{itemize}
Two service time scenarios are considered with the above means. In the \emph{Exp} scenario, both service times are exponentially distributed. In the \emph{PH} scenario, the edge service time is Erlang-2 distributed (coefficient of variation $1/\sqrt{2}$, reflecting the low variability of inference on a dedicated accelerator), and the cloud service time is the sum of an exponentially distributed communication delay with mean $0.15$ and an exponentially distributed processing time with mean $0.10$, i.e., a hypoexponential distribution of order 2 (coefficient of variation $0.72$). The \ac{PH} scenario is solved with the extension of Section~\ref{sec:ph}.
The performance of the \ac{EO} and \ac{CO} benchmarks follows from Theorem~\ref{th:singleserver}: $(\bar{\Delta}, V(\eta), \bar{J})$ equals $(2.417, 0.533, 0.667)$ for \ac{EO} and $(1.264, 0.181, 2.381)$ for \ac{CO} in the Exp scenario, and $(2.291, 0.529, 0.692)$ for \ac{EO} and $(1.258, 0.177, 2.403)$ for \ac{CO} in the PH scenario. In both scenarios the \ac{CO} policy is fresher than the \ac{EO} policy in both metrics, at about $3.5$ times the usage cost, so that the trade-off is non-trivial (Remark~\ref{rem:nontrivial}). Simulation results are obtained from a single run of $10^6$ task arrivals per data point. At this run length, the initial transient is negligible, and the 95\% confidence half-width of the simulated mean \ac{API}, estimated by $20$ batch means, is below $0.5\%$ of the estimate at all data points.
\begin{figure}[t]
    \centering
    \includegraphics[width=0.55\linewidth]{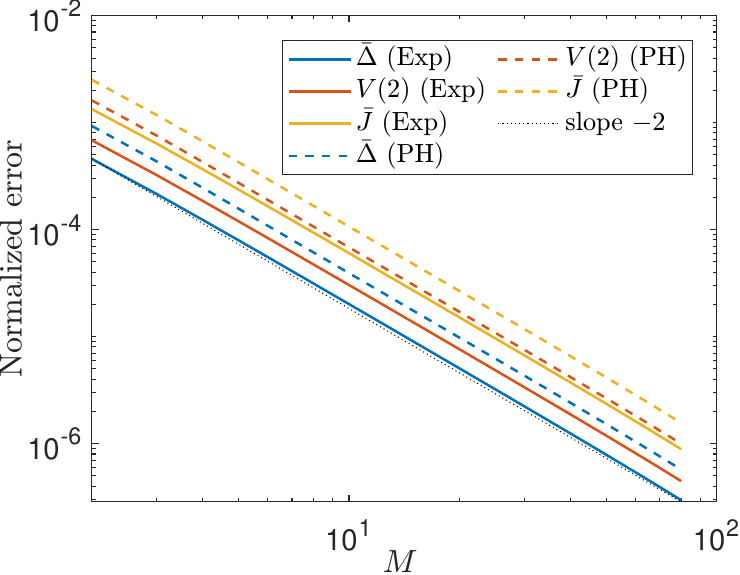}
    \caption{Normalized error in the mean \ac{API} $\bar{\Delta}$, the \ac{AVP} $V(\eta)$ and the usage cost $\bar{J}$ as a function of the number of cells $M$ (log-log scale), when the ground truth is obtained with $M=320$, for $\tau = 1$ and the Exp (solid) and PH (dashed) scenarios. The dotted reference line has slope $-2$.}
    \label{fig:Example0}
\end{figure}
In the first example, we study the impact of the number of cells, $M$, on the accuracy of the proposed numerical method when the threshold is $\tau = 1$. We obtain the three performance figures $\bar{\Delta}$, $V(\eta)$ and $\bar{J}$ with $M=320$ and take them as ground truth. The normalized error with respect to the ground truth is depicted in log-log scale as a function of $M$ in Fig.~\ref{fig:Example0}, for both scenarios. In all cases the error decays with slope $-2$, confirming the second-order convergence of the midpoint Nystr\"om method predicted in Section~\ref{sec:num1}, for exponential as well as \ac{PH} service times. With $M=10$ the normalized error is about $10^{-4}$ or less, and with $M=40$ it is below $10^{-5}$ for all three figures. In the remainder of the examples, we fix $M=50$.

\begin{figure}[bth]
    \centering
    \includegraphics[width=0.9\linewidth]{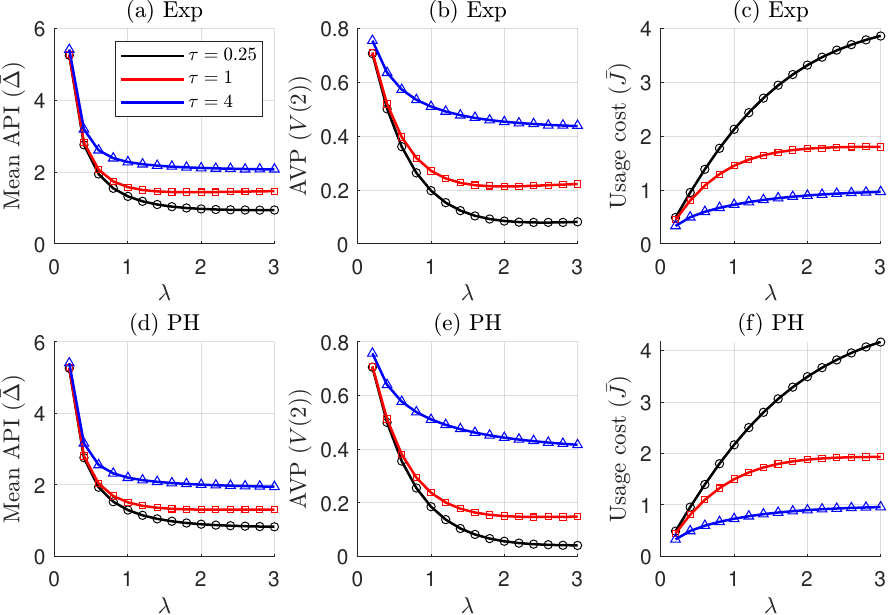}
    \caption{Mean \ac{API} $\bar{\Delta}$ (a,d), \ac{AVP} $V(2)$ (b,e), and usage cost $\bar{J}$ (c,f) as a function of the task arrival rate $\lambda$ for $\tau \in \{0.25,1,4 \}$, using the proposed numerical method (curves) and simulations (markers), for the Exp (a--c) and PH (d--f) scenarios.}
    \label{fig:Example1}
\end{figure}
In the second example, we validate the proposed numerical method by comparing it with simulations for varying arrival rate $\lambda$ and for three values of the threshold $\tau=0.25, 1, 4$, in both scenarios. The results are depicted in Fig.~\ref{fig:Example1} for the mean \ac{API} $\bar{\Delta}$, the \ac{AVP} $V(\eta)$, and the usage cost $\bar{J}$, which clearly demonstrates that there is strong agreement between the numerical method and simulations for all values of $\lambda$ and $\tau$ we have studied, for exponential as well as \ac{PH} service times. For all $\lambda$, $\bar{\Delta}$ and $V(\eta)$ decrease and $\bar{J}$ increases as $\tau$ decreases. The PH scenario yields slightly lower \ac{API} figures for the same mean service times, owing to the lower variability.

\begin{figure}[b]
    \centering
    \includegraphics[width=0.8\linewidth]{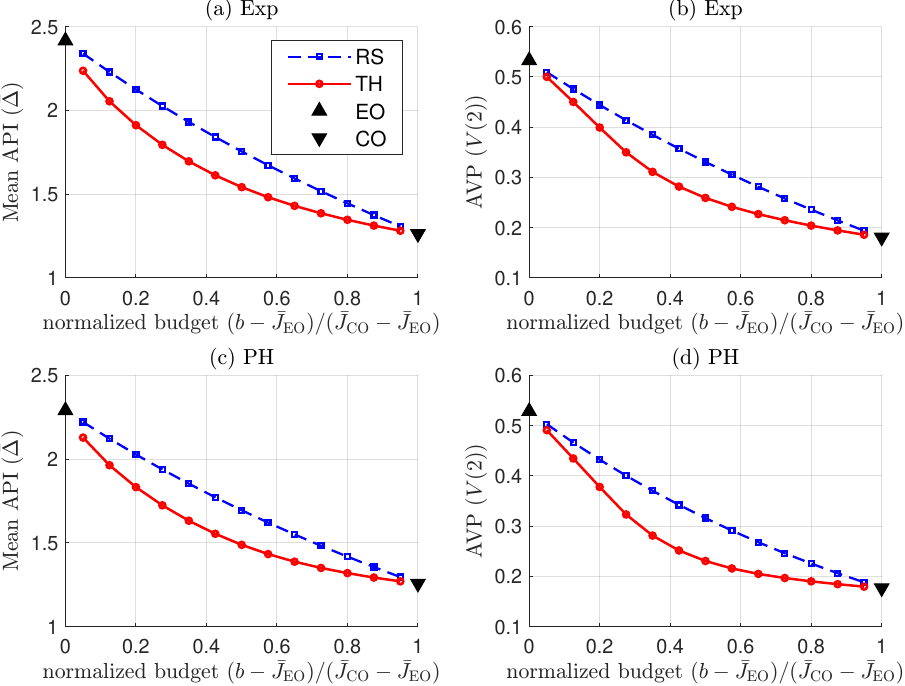}
    \caption{Mean \ac{API} (a,c) and \ac{AVP} $V(2)$ (b,d) of the threshold policy with threshold $\tau_b$ meeting the usage cost budget $b$ (Algorithm~\ref{alg:budget}) and of the \ac{RS} policy meeting the same budget, as a function of the budget normalized to $[\bar{J}_{\text{EO}}, \bar{J}_{\text{CO}}]$, for the Exp (a,b) and PH (c,d) scenarios. Triangles mark the \ac{EO} and \ac{CO} policies.}
    \label{fig:Example2a}
\end{figure}
In the third example, we address the optimization problem \eqref{optimization}. For every budget $b \in (\bar{J}_{\text{EO}}, \bar{J}_{\text{CO}})$, the \ac{CO} policy is infeasible and the \ac{EO} policy does not use the available budget. We find the threshold $\tau_b$ with $\bar{J}(\tau_b) = b$ by Algorithm~\ref{alg:budget} with tolerance $\epsilon = 10^{-4}$. We first verified on a grid of \chg{thirteen thresholds between $0.05$ and $6$} that $\bar{J}(\tau)$ is decreasing and $\bar{\Delta}(\tau)$, $V_\tau(\eta)$ are increasing in $\tau$ in both scenarios (Remark~\ref{rem:bisection}). We compare with the \ac{RS} policy whose probability $q_b$ meets the same budget. Fig.~\ref{fig:Example2a} depicts $\bar{\Delta}$ and $V(\eta)$ of the two policies as a function of the normalized budget $(b - \bar{J}_{\text{EO}})/(\bar{J}_{\text{CO}} - \bar{J}_{\text{EO}})$. The threshold policy outperforms the \ac{RS} policy at every budget, in both scenarios and for both metrics. The gap is largest at about $35$ to $45\%$ of the budget range. With half of the budget range ($\tau_b \approx 0.9$), the threshold policy reduces the mean \ac{API} with respect to \ac{EO} by $36.2\%$ (Exp) and $35.0\%$ (PH), whereas \ac{RS} reduces it by $27.4\%$ and $26.0\%$. The corresponding \ac{AVP} reductions are $51.3\%$ and $56.3\%$ for the threshold policy and $37.9\%$ and $40.2\%$ for \ac{RS}. The \ac{CO} policy reduces the mean \ac{API} by $47.7\%$ and $45.1\%$ and the \ac{AVP} by $66.1\%$ and $66.5\%$. The threshold policy spends the cloud budget only when the \ac{API} is large, which is where a fast service removes the most age. The \ac{RS} policy spends part of its budget on tasks that find a small \ac{API}. Time sharing between \ac{EO} and \ac{CO} meets the budget only in the long run and achieves the straight line connecting the \ac{EO} and \ac{CO} points in Fig.~\ref{fig:Example2a}. The \ac{RS} curve lies slightly below that line. \chg{Table~\ref{tab:lambda} shows how the gains depend on the arrival rate $\lambda$, again at half of the budget range. For each $\lambda$, it gives the threshold $\tau_b$, the cloud probability $q_b$ of \ac{RS} that meets the same budget, and the reductions of the mean \ac{API} and of the \ac{AVP} with respect to \ac{EO}. The two scenarios give very similar results. Three observations follow. First, the gains of both policies with respect to \ac{EO} grow with $\lambda$. At $\lambda=0.1$, the threshold policy reduces the mean \ac{API} by less than $6\%$, and at $\lambda=8$ by more than $54\%$. Second, the gains saturate at high loads. Between $\lambda=4$ and $\lambda=8$, the \ac{AVP} reduction of the threshold policy does not change, and the mean \ac{API} reduction grows by less than two percentage points. Third, the advantage of the threshold policy over \ac{RS} is not monotone in $\lambda$. It is largest at moderate loads, $\lambda$ between $1$ and $2$, where it reaches $9$ percentage points for the mean \ac{API} and $13$ to $17$ points for the \ac{AVP}. It is about $2$ points for the mean \ac{API} and below $1$ point for the \ac{AVP} at $\lambda=0.1$, and it decreases again for $\lambda \geq 4$. The threshold $\tau_b$ decreases from about $6.9$ at $\lambda=0.1$ to about $0.2$ at $\lambda=8$, and $q_b$ increases from about $0.5$ to about $0.78$.}

\begin{table}[!htb]
\centering
\caption{\chg{Threshold $\tau_b$, cloud probability $q_b$ of \ac{RS}, and reduction (\%) of the mean \ac{API} and of the \ac{AVP} $V(2)$ with respect to \ac{EO} at half of the budget range, for the threshold policy (TH) and \ac{RS}. The columns $\Delta$ give the difference TH$-$RS in percentage points.}}
\label{tab:lambda}
\chg{\small
\begin{tabular}{ccc|ccc|ccc}
\toprule
 & & & \multicolumn{3}{c|}{Mean \ac{API}} & \multicolumn{3}{c}{\ac{AVP}} \\
$\lambda$ & $\tau_b$ & $q_b$ & TH & RS & $\Delta$ & TH & RS & $\Delta$ \\
\midrule
\multicolumn{9}{l}{\emph{Exp scenario}} \\
$0.1$ & $6.943$ & $0.502$ & $5.8$ & $3.5$ & $2.3$ & $3.6$ & $3.2$ & $0.3$ \\
$0.25$ & $2.904$ & $0.511$ & $13.1$ & $8.2$ & $4.9$ & $10.6$ & $8.6$ & $2.0$ \\
$0.5$ & $1.602$ & $0.535$ & $22.8$ & $15.5$ & $7.3$ & $25.8$ & $18.8$ & $6.9$ \\
$1$ & $0.883$ & $0.588$ & $36.2$ & $27.4$ & $8.8$ & $51.3$ & $37.9$ & $13.4$ \\
$2$ & $0.481$ & $0.667$ & $47.6$ & $38.9$ & $8.7$ & $71.9$ & $57.4$ & $14.5$ \\
$4$ & $0.284$ & $0.737$ & $52.9$ & $45.2$ & $7.7$ & $76.8$ & $65.0$ & $11.8$ \\
$8$ & $0.190$ & $0.777$ & $54.4$ & $47.3$ & $7.0$ & $76.8$ & $66.6$ & $10.2$ \\
\midrule
\multicolumn{9}{l}{\emph{PH scenario}} \\
$0.1$ & $6.936$ & $0.502$ & $5.8$ & $3.4$ & $2.3$ & $4.0$ & $3.6$ & $0.4$ \\
$0.25$ & $2.843$ & $0.509$ & $12.9$ & $7.9$ & $5.0$ & $11.7$ & $9.3$ & $2.4$ \\
$0.5$ & $1.597$ & $0.530$ & $22.1$ & $14.7$ & $7.4$ & $28.2$ & $19.8$ & $8.4$ \\
$1$ & $0.926$ & $0.581$ & $35.0$ & $26.0$ & $9.0$ & $56.3$ & $40.2$ & $16.1$ \\
$2$ & $0.512$ & $0.664$ & $47.5$ & $38.5$ & $9.0$ & $80.1$ & $63.1$ & $17.0$ \\
$4$ & $0.313$ & $0.740$ & $53.8$ & $45.9$ & $7.9$ & $86.1$ & $73.0$ & $13.1$ \\
$8$ & $0.226$ & $0.781$ & $55.5$ & $48.4$ & $7.1$ & $86.0$ & $75.0$ & $11.0$ \\
\bottomrule
\end{tabular}}
\end{table}

\FloatBarrier
\section{Conclusions}
\label{sec:conclusions}
We studied age-dependent server selection in a status update system with random arrivals and a single overwrite buffer, in the setting of hybrid edge/cloud computation offloading. A buffered task learns its server only when it enters service, which couples the decision to the residual service time of the task ahead of it. We showed that the distribution of an auxiliary virtual age process at arrival epochs is the invariant distribution of a Markov chain on a general state space. This distribution is characterized by a system of Fredholm integral equations of the second kind, which is new to the \ac{AoI} literature. We solved the system by a midpoint Nystr\"om method whose kernel evaluations are absorption probabilities of multi-regime absorbing Markov chains. The \ac{API} distribution, its mean and the age violation probability then follow exactly from the discretized virtual age distribution, and the error decays as $O(M^{-2})$ in our numerical studies. We extended the framework to phase-type service times and derived closed-form expressions for the edge-only, cloud-only and random selection benchmarks. The method was validated against simulations. In the case study, the threshold policy obtained by bisection for a given usage cost budget is considerably fresher than random selection with the same budget. Future work includes systems with more than two servers, simultaneous service with out-of-order completions, non-Poisson arrivals, congested clouds modeled by Markov-modulated service times, and the structural analysis of threshold policies in the buffered random-arrival setting.


\begin{thebibliography}{10}
\providecommand{\url}[1]{#1}
\csname url@samestyle\endcsname
\providecommand{\newblock}{\relax}
\providecommand{\bibinfo}[2]{#2}
\providecommand{\BIBentrySTDinterwordspacing}{\spaceskip=0pt\relax}
\providecommand{\BIBentryALTinterwordstretchfactor}{4}
\providecommand{\BIBentryALTinterwordspacing}{\spaceskip=\fontdimen2\font plus
\BIBentryALTinterwordstretchfactor\fontdimen3\font minus \fontdimen4\font\relax}
\providecommand{\BIBforeignlanguage}[2]{{%
\expandafter\ifx\csname l@#1\endcsname\relax
\typeout{** WARNING: IEEEtran.bst: No hyphenation pattern has been}%
\typeout{** loaded for the language `#1'. Using the pattern for}%
\typeout{** the default language instead.}%
\else
\language=\csname l@#1\endcsname
\fi
#2}}
\providecommand{\BIBdecl}{\relax}
\BIBdecl

\bibitem{kaul_etal_infocom12}
S.~{Kaul}, R.~{Yates}, and M.~{Gruteser}, ``Real-time status: How often should one update?'' in \emph{Proc. IEEE INFOCOM}, March 2012, pp. 2731--2735.

\bibitem{yates_survey}
R.~D. Yates, Y.~Sun, D.~R. Brown, S.~K. Kaul, E.~Modiano, and S.~Ulukus, ``Age of information: An introduction and survey,'' \emph{IEEE J. Sel. Areas Commun.}, vol.~39, no.~5, pp. 1183--1210, May 2021.

\bibitem{yates_kaul_TIT19}
R.~D. Yates and S.~K. Kaul, ``The age of information: Real-time status updating by multiple sources,'' \emph{IEEE Trans. Inf. Theory}, vol.~65, no.~3, pp. 1807--1827, March 2019.

\bibitem{yates2020age}
R.~D. Yates, ``The age of information in networks: Moments, distributions, and sampling,'' \emph{IEEE Trans. Inf. Theory}, vol.~66, no.~9, pp. 5712--5728, September 2020.

\bibitem{akar_gamgam_comlet23}
N.~Akar and E.~O. Gamgam, ``Distribution of age of information in status update systems with heterogeneous information sources: An absorbing {M}arkov chain-based approach,'' \emph{IEEE Commun. Lett.}, vol.~27, no.~8, pp. 2024--2028, August 2023.

\bibitem{akar_Asilomar}
N.~Akar, I.~Cosandal, and S.~Ulukus, ``Age-dependent server selection in a dual-server status update system,'' in \emph{Proc. 59th Asilomar Conf. Signals, Syst., Comput.}, Monterey, CA, USA, October 2025, pp. 1058--1062.

\bibitem{akar_cosandal_ulukus_arxiv25}
------, ``Age of information with age-dependent server selection,'' arXiv:2512.18457, December 2025.

\bibitem{sathyavageeswaran_yates_etal2024}
N.~Sathyavageeswaran, R.~D. Yates, A.~D. Sarwate, and N.~Mandayam, ``Timely offloading in mobile edge cloud systems,'' in \emph{Proc. IEEE Inf. Theory Workshop (ITW)}, 2024, pp. 133--138.

\bibitem{li_etal_iotj21}
R.~Li, Q.~Ma, J.~Gong, Z.~Zhou, and X.~Chen, ``Age of processing: Age-driven status sampling and processing offloading for edge-computing-enabled real-time {IoT} applications,'' \emph{IEEE Internet Things J.}, vol.~8, no.~19, pp. 14\,471--14\,484, 2021.

\bibitem{costa_etal_TIT16}
M.~Costa, M.~Codreanu, and A.~Ephremides, ``On the age of information in status update systems with packet management,'' \emph{IEEE Trans. Inf. Theory}, vol.~62, no.~4, pp. 1897--1910, 2016.

\bibitem{costa_peak}
M.~{Costa}, M.~{Codreanu}, and A.~{Ephremides}, ``Age of information with packet management,'' in \emph{Proc. IEEE Int. Symp. Inf. Theory (ISIT)}, June 2014, pp. 1583--1587.

\bibitem{albrecher2019inhomogeneous}
H.~Albrecher and M.~Bladt, ``Inhomogeneous phase-type distributions and heavy tails,'' \emph{J. Appl. Probab.}, vol.~56, no.~4, pp. 1044--1064, 2019.

\bibitem{albrecher2022fitting}
H.~Albrecher, M.~Bladt, and J.~Yslas, ``Fitting inhomogeneous phase-type distributions to data: the univariate and the multivariate case,'' \emph{Scand. J. Stat.}, vol.~49, no.~1, pp. 44--77, 2022.

\bibitem{rahman2007}
M.~Rahman, \emph{Integral Equations and Their Applications}.\hskip 1em plus 0.5em minus 0.4em\relax Southampton, UK: WIT Press, 2007.

\bibitem{atkinson1997}
K.~E. Atkinson, \emph{The Numerical Solution of Integral Equations of the Second Kind}, ser. Cambridge Monographs on Applied and Computational Mathematics.\hskip 1em plus 0.5em minus 0.4em\relax Cambridge, UK: Cambridge University Press, 1997, vol.~4.

\bibitem{kress2014}
R.~Kress, \emph{Linear Integral Equations}, 3rd~ed., ser. Applied Mathematical Sciences.\hskip 1em plus 0.5em minus 0.4em\relax New York, NY: Springer, 2014, vol.~82.

\bibitem{bhati_pillai_vaze2021}
A.~Bhati, S.~R.~B. Pillai, and R.~Vaze, ``On the age of information of a queuing system with heterogeneous servers,'' in \emph{Proc. Nat. Conf. Commun. (NCC)}, 2021, pp. 1--6.

\bibitem{akar_ulukus_tcom25}
N.~Akar and S.~Ulukus, ``Age of information in a single-source generate-at-will dual-server status update system,'' \emph{IEEE Trans. Commun.}, vol.~73, no.~9, pp. 7431--7444, 2025.

\bibitem{lin_kumar1984}
W.~Lin and P.~R. Kumar, ``Optimal control of a queueing system with two heterogeneous servers,'' \emph{IEEE Trans. Autom. Control}, vol.~29, no.~8, pp. 696--703, 1984.

\bibitem{walrand1984}
J.~Walrand, ``A note on `{O}ptimal control of a queueing system with two heterogeneous servers','' \emph{Syst. Control Lett.}, vol.~4, no.~3, pp. 131--134, 1984.

\bibitem{koole1995}
G.~Koole, ``A simple proof of the optimality of a threshold policy in a two-server queueing system,'' \emph{Syst. Control Lett.}, vol.~26, no.~5, pp. 301--303, 1995.

\bibitem{jeff_modiano2025}
D.~Jeff and E.~Modiano, ``Optimal service mode assignment in a simple computation offloading system: Extended version,'' \emph{arXiv preprint arXiv:2509.18356}, 2025.

\bibitem{jianhang_jie_ton25}
J.~Zhu and J.~Gong, ``Multi-source peak age of information optimization in mobile edge computing systems,'' \emph{IEEE Trans. Netw.}, vol.~34, pp. 546--561, 2026.

\bibitem{zeng_etal_iotj24}
Y.~Zeng, Y.~Zeng, J.~Chen, Y.~Shen, L.~Li, P.~Cong, J.~Zhou, and K.~Li, ``{AoI}-oriented computation offloading and resource allocation for end-edge-cloud computing systems,'' \emph{IEEE Internet Things J.}, vol.~12, no.~19, pp. 41\,118--41\,134, 2025.

\bibitem{kesidis_dynamic_preemption}
G.~Kesidis, T.~Konstantopoulos, and M.~A. Zazanis, ``Age of information distribution under dynamic service preemption,'' arXiv:2104.11393, October 2021.

\bibitem{yates_isit18}
R.~D. Yates, ``Status updates through networks of parallel servers,'' in \emph{Proc. IEEE Int. Symp. Inf. Theory (ISIT)}, Vail, CO, USA, 2018, pp. 2281--2285.

\bibitem{celik_le_modiano2010}
G.~D. Celik, L.~B. Le, and E.~Modiano, ``Scheduling in parallel queues with randomly varying connectivity and switchover delay,'' in \emph{Proc. IEEE INFOCOM}, Shanghai, China, 2011, pp. 316--320.

\bibitem{celik2012dynamic}
------, ``Dynamic server allocation over time-varying channels with switchover delay,'' \emph{IEEE Trans. Inf. Theory}, vol.~58, no.~9, pp. 5856--5877, 2012.

\bibitem{neuts81}
M.~F. Neuts, \emph{Matrix-Geometric Solutions in Stochastic Models: An Algorithmic Approach}.\hskip 1em plus 0.5em minus 0.4em\relax New York, NY, USA: Dover Publications, 1994.

\bibitem{telek_book}
L.~Lakatos, L.~Szeidl, and M.~Telek, \emph{Introduction to Queueing Systems with Telecommunication Applications}, 2nd~ed.\hskip 1em plus 0.5em minus 0.4em\relax Cham, Switzerland: Springer, 2019.

\bibitem{meyn_tweedie}
S.~Meyn and R.~L. Tweedie, \emph{Markov Chains and Stochastic Stability}, 2nd~ed.\hskip 1em plus 0.5em minus 0.4em\relax Cambridge, UK: Cambridge University Press, 2009.

\bibitem{osborn1975}
J.~E. Osborn, ``Spectral approximation for compact operators,'' \emph{Math. Comput.}, vol.~29, no. 131, pp. 712--725, 1975.

\bibitem{atkinson1975}
K.~E. Atkinson, ``Convergence rates for approximate eigenvalues of compact integral operators,'' \emph{SIAM J. Numer. Anal.}, vol.~12, no.~2, pp. 213--222, 1975.

\bibitem{inoue_etal_TIT19}
Y.~Inoue, H.~Masuyama, T.~Takine, and T.~Tanaka, ``A general formula for the stationary distribution of the age of information and its application to single-server queues,'' \emph{IEEE Trans. Inf. Theory}, vol.~65, no.~12, pp. 8305--8324, December 2019.

\end{thebibliography}

\appendix[Proof of Theorem \ref{th:virtual_reduced}]
The term $T(z) = \int_{x=0}^{\infty} \bm{\phi}(x) \int_{y=0}^z e^{\bm{G}y} \bm{g} \big(\ind{x+y<\tau} \bm{e_1} +\ind{x+y>\tau} \bm{e_2}\big) \bm{F}(z,y) \dd{y} \dd{x}$ is common to \eqref{eq:phi0} and \eqref{eq:phizvec}, where $\bm{F}(z,y)$ stands for $\int_{u=0}^{z-y} e^{\bm{G}u} \bm{g} e^{-\lambda (z-y-u)} \lambda \dd{u}$ in \eqref{eq:phi0} and for $e^{\bm{G}(z-y)}\lambda$ in \eqref{eq:phizvec}. Writing $\ind{x+y<\tau}\bm{e_1} + \ind{x+y>\tau}\bm{e_2} = \ind{x+y<\tau}(\bm{e_1}-\bm{e_2}) + \bm{e_2}$ and splitting the outer integral at $x = \tau - z$ and $x=\tau$ gives
\begin{align}
T(z) & = \int_{x=0}^{(\tau-z)^+} \!\!\bm{\phi}(x) \int_{y=0}^{z} e^{\bm{G}y} \bm{g} (\bm{e_1}-\bm{e_2}) \bm{F}(z,y) \dd{y} \dd{x} \nonumber \\
& + \int_{x=(\tau-z)^+}^{\tau} \!\!\bm{\phi}(x) \int_{y=0}^{\tau-x} e^{\bm{G}y} \bm{g} (\bm{e_1}-\bm{e_2}) \bm{F}(z,y) \dd{y} \dd{x} \nonumber \\
& + \Big(\int_{x=0}^{\tau} \!\!\bm{\phi}(x) \dd{x} + \bm{\varphi}\Big) \int_{y=0}^z e^{\bm{G}y} \bm{g} \bm{e_2} \bm{F}(z,y) \dd{y}, \label{eq:zley}
\end{align}
where $(\tau-z)^+ = \max(\tau-z,0)$, since the indicator equals one for $y < \tau - x$ only. Substituting \eqref{eq:zley} into \eqref{eq:phizvec} for $z < \tau$ gives \eqref{eq:phizvecth}. Integrating \eqref{eq:phi0} from $z=0$ to $\tau$ and from $z=\tau$ to $\infty$ with \eqref{eq:zley}, interchanging the order of integration gives \eqref{eq:kappa1th} and \eqref{eq:kappa2th}, respectively. In the integration over $z\in[\tau,\infty)$, the service of the tagged task may also end after $\tau$, which gives the term $\bm{\kappa}e^{\bm{G}\tau}(-\bm{G})^{-1}\bm{g}$. For $y>\tau$, the range of $u$ before $\tau$ is empty, which gives the last term of \eqref{eq:kappa2th}. Likewise, integrating \eqref{eq:phizvec} from $z=\tau$ to $\infty$ with \eqref{eq:zley} and using $\int_{z=\tau}^\infty e^{\bm{G}(z-y)} \dd{z} = e^{\bm{G}(\tau-y)}(-\bm{G})^{-1}$ for $y \leq \tau$ and $\int_{z=y}^\infty e^{\bm{G}(z-y)} \dd{z} = (-\bm{G})^{-1}$ for $y > \tau$ gives \eqref{eq:varphivecth}.

\begin{acronym}
\acro{LCFS}{last-come-first-served}
\acro{API}{age of processed information}
\acro{AoI}{age of information}
\acro{SHS}{stochastic hybrid system}
\acro{PH}{phase-type}
\acro{AMC}{absorbing Markov chain}
\acro{MRAMC}{multi-regime absorbing Markov chain}
\acro{MEC}{mobile edge computing}
\acro{AoP}{age of processing}
\acro{IoT}{Internet of Things}
\acro{CTMC}{continuous-time Markov chain}
\acro{IPH}{inhomogeneous phase-type}
\acro{IAMC}{inhomogeneous absorbing Markov chain}
\acro{MRPH}{multi-regime  phase-type}
\acro{DTMC}{discrete time Markov chain}
\acro{GPU}{graphics processing unit}
\acro{AVP}{age violation probability}
\acro{EO}{edge-only}
\acro{CO}{cloud-only}
\acro{RS}{random selection}
\end{acronym}

\end{document}